\documentclass[12pt]{article}

\usepackage[utf8]{inputenc}
\usepackage[english]{babel}
\usepackage{helvet}
\usepackage[centertags]{amsmath}
\usepackage{amssymb,amsthm,mathtools}
\usepackage{bm}
\usepackage{amsbsy}
\usepackage{graphicx}
\usepackage{appendix}
\usepackage{mathrsfs}
\usepackage{epsfig}
\usepackage{color}
\usepackage{euscript}
\usepackage{multirow}

\newtheorem{theorem}{Theorem}
\theoremstyle{definition}
\newtheorem{definition}{Definition}
\theoremstyle{remark}

\newcommand{\R}{\mathbb R}
\newcommand{\Z}{\mathbb Z}
\newcommand{\K}{\mathcal K}
\newcommand{\Sg}{\mathcal S}
\newcommand{\dd}{\mathrm d}
\newcommand{\eps}{\varepsilon}

\definecolor{dgreen}{rgb}{0,0.6,0}

\definecolor{darkblue}{rgb}{0., 0, 1}

\definecolor{purple}{rgb}{0.65,0.,0.78}

\definecolor{orange}{rgb}{0.89,0.42,0.05}

\newcommand{\be}{\begin{equation}}
\newcommand{\ee}{\end{equation}}
\newcommand{\bea}{\begin{eqnarray}}
\newcommand{\eea}{\end{eqnarray}}

\numberwithin{equation}{section}
\usepackage{jheppubm}

\title{Entropy of Black Hole Singularities
}

\author{ Igor Volovich}
\affiliation{Steklov Mathematical Institute, Russian Academy of Sciences, \\ Gubkina Street, 8, 119991 Moscow, Russia}

\emailAdd{volovich@mi-ras.ru}

\abstract{An extension of Schwarzschild--Kruskal black hole spacetime is constructed in the category of piecewise-smooth geometric structures. The analogy with billiard books plays an essential role. The extension is not unique. The various extensions are described by tree graphs. Thus, a multiverse is associated with each extension. Within this approach, a complete piecewise-smooth Hamiltonian flow of geodesics is constructed.

\par\medskip

We propose to describe the uncertainty in the choice of extension beyond the singularity by means of information entropy. A probability distribution is introduced on an ensemble of tree graphs, and the entropy corresponds to this distribution. A spherically symmetric black hole is characterized not only by its mass parameter but also by a probability distribution on random tree graphs, i.e., multiverses. In addition to the well-known Bekenstein--Hawking thermodynamic entropy associated with the horizon, a black hole also possesses a second entropy, of an informational nature, associated with the curvature singularity.
The singularity entropy is also considered for the metrics of the charged Reissner--Nordstr\"om black hole and the rotating Kerr black hole.

} 
\begin{document}

%\bf\boldmath\Large
\maketitle
\section{Introduction}\label{Sect:intro}
In the present work, a piecewise-smooth extension of black hole spacetime beyond the black hole singularity is constructed. We propose to describe the uncertainty in the choice of such an extension by means of information entropy.
\par\medskip

In the classical smooth formulation of general relativity, spacetime is a pair $(\mathcal M,g)$, where $\mathcal M$ is a connected smooth four-dimensional manifold and $g$ is a smooth nondegenerate Lorentzian metric of signature $(-,+,+,+)$. Geodesics with affine parameter $\lambda$ are smooth curves. For a given initial point and tangent vector, there exists a unique maximal geodesic. Maximality means that it cannot be extended within the same spacetime. Its interval of definition may, however, be bounded on one or both sides.
\par\medskip

Penrose's singularity theorem (1965)~\cite{Penrose,HawkingEllis} is one of the fundamental results of general relativity. In its classical formulation, a connected, time-oriented smooth spacetime is assumed to be globally hyperbolic, to possess a noncompact Cauchy surface, and to satisfy the null convergence condition
\[
 R_{\mu\nu}k^\mu k^\nu\geq 0
 \qquad\text{for every null vector }k
\]
and to contain a closed future trapped surface, i.e., a compact spacelike two-dimensional surface without boundary, both of whose future-directed null normal congruences have negative expansions. Then spacetime is future null geodesically incomplete. In other words, there exists a null geodesic inextendible within this spacetime with a finite upper limit of the affine parameter.
\par\medskip

What happens to the motion of a free particle if its geodesic terminates at a finite value of the affine parameter? In formulating this question, it is essential to distinguish the following four statements.
\begin{enumerate}
\item Spacetime is geodesically incomplete.
\item Spacetime contains a curvature singularity.
\item Spacetime admits no extension within a given class of Lorentzian metrics.
\item Geodesic dynamics admits no continuation in an extended phase space.
\end{enumerate}
Penrose's theorem establishes the first statement for null geodesics. The remaining three require independent justification. In particular, geodesic incompleteness does not in itself imply the divergence of curvature invariants. To investigate the fourth statement, one must specify which limiting data of the trajectory are retained and which law relates them to the initial data for subsequent motion.
Consider the Schwarzschild solution of Einstein's equations for a spherically symmetric black hole in units $G=c=1$. For $M>0$, the metric takes the form
\begin{equation}\label{eq:schw_metric_intro}
 ds^2=-A(r)\dd t^2+A(r)^{-1}\dd r^2+r^2\dd\Omega_2^2,
 \qquad A(r)=1-\frac{2M}{r}.
\end{equation}
where $r>0$, $t\in {\mathbb R}$, and $\dd\Omega_2^2$ is the metric on the unit sphere $S^2$ \cite{HawkingEllis}. The singularity at $r=2M$ is a coordinate singularity. In the maximal analytic extension of the Schwarzschild solution~\cite{Kruskal,Szekeres,MTW}, the horizon is regular, and no additional conditions are needed for a geodesic to cross it. In contrast, as $r\to0$, the Kretschmann invariant
\[
 K=R_{\mu\nu\rho\sigma}R^{\mu\nu\rho\sigma}=\frac{48M^2}{r^6}
\]
diverges. Causal geodesics can reach $r=0$ in finite affine time~\cite{MTW}. The divergence of the curvature precludes a regular $C^2$ extension through such a point. A stronger statement was proved in~\cite{Sbierski}. The maximal Schwarzschild spacetime is inextendible even in the class of continuous nondegenerate Lorentzian metrics.
\par\medskip

Under its hypotheses, Penrose's theorem~\cite{Penrose} establishes null geodesic incompleteness. The question remains whether motion can be continued beyond the finite value of the affine parameter at which the geodesic terminates, if the state space is extended and a transition law is specified on its boundary.
We shall use the analogy with billiard theory, which deals with nonsmooth, piecewise-smooth trajectories \cite{KozlovTreshchev1991,Tabachnikov}.
\par\medskip

One of the mathematical motivations for the present work is the theory of topological billiards and billiard books developed by A.~T.~Fomenko and V.~V.~Vedyushkina
\cite{FomenkoVedyushkina2017,FomenkoVedyushkina2023}.
In this theory, dynamics is considered on spaces formed by gluing several billiard domains, and the transition law between sheets is specified in addition to the geometry of the glued space.
\par\medskip

Unlike the billiard books considered in \cite{FomenkoVedyushkina2017,FomenkoVedyushkina2023}, in our case noncompact Kruskal spacetime manifolds are glued together. Moreover, in the variables considered below, the corresponding components of the particle momentum may grow without bound as the singular boundary is approached. Another feature of the proposed construction is the probabilistic nature of the transition through the singularity. It is precisely this feature that makes it natural to introduce branching entropy.
\par\medskip

The analogy with billiard books makes it possible to distinguish two questions: which sheets have a common boundary, and according to what law does a particle pass from one sheet to another?
We introduce the following terminology.
By a Universe we shall mean maximally analytically extended Kruskal spacetime, containing two exterior regions, a black hole region, and a white hole region. We shall call each such Universe a sheet. Each sheet has a time orientation and two singular boundaries corresponding to $r=0$: the future singular boundary $\Sigma^+$ bounding the black hole region and the past singular boundary $\Sigma^-$ bounding the white hole region.
In standard dimensionless Kruskal coordinates $(T,X)$, normalized so that $T^2-X^2=1$ at $r=0$, these boundaries are given by
\[
  \Sigma^+:\quad T=\sqrt{1+X^2},
  \qquad
  \Sigma^-:\quad T=-\sqrt{1+X^2}.
\]

\begin{figure}[htbp]
  \centering
\includegraphics[width=0.85\linewidth]{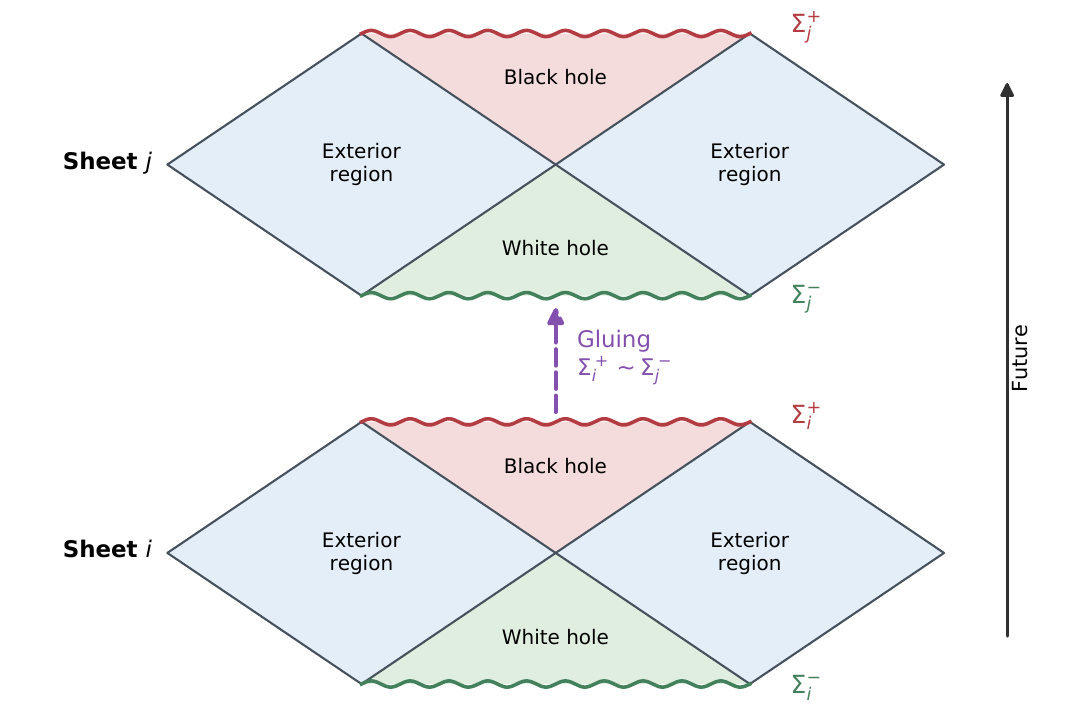}
  \caption{Schematic representation of the gluing of two Kruskal diagrams. The future singular boundary of sheet $i$ is identified with the past singular boundary of sheet $j$. The direction of time is the same on both sheets.}
  \label{fig:volovich-kruskal-gluing}
\end{figure}

The fundamental principle of the proposed construction is the identification of the future singular boundary of one Universe with the past singular boundary of another Universe or of several other Universes. The time orientation of each sheet is preserved. Thus, under the proposed transition law, a particle moving along a geodesic into the black hole region of one Universe and reaching its future singularity can continue its motion from the white hole region of another Universe. Such an identification is shown schematically in Fig.~\ref{fig:volovich-kruskal-gluing}.

We call a collection of such sheets with prescribed identifications of their singular boundaries a multiverse. The time orientation of the sheets allows the system of gluings to be represented by a directed graph: its vertices correspond to individual Universes, and a directed edge $i\longrightarrow j$ corresponds to an admissible transition through the seam $\Sigma_i^+\sim\Sigma_j^-$. If the future boundary of one Universe is identified with the past boundaries of several Universes, the possible continuations of a geodesic branch.
\par\medskip

In our construction, the Lorentzian metric is defined only on the open sheets, and not on the singular seams themselves. By continuation of a geodesic across a seam we mean the matching of an incoming geodesic on one sheet to an outgoing geodesic on another sheet in accordance with an additionally prescribed momentum transfer law, rather than a smooth geodesic extension in a single Lorentzian manifold.
It is the set of possible continuations of a single geodesic that branches, not the particle itself: in each individual realization the particle remains a single particle and follows one path. The transition probabilities are specified in addition to the metric, the boundary identification rule, and the momentum transfer law.
The idea of a multisheet extension by analogy with optical billiards was proposed in~\cite{Volovich2026}. Linear chain graphs and the corresponding self-adjoint extensions of the Liouville operators are studied in~\cite{IVVS}.

\par\medskip

Let us clarify what imprint the number of Universes accessible to a particle at $r=0$ leaves on its motion. If only one exit is available at each seam, the particle trajectory does not branch. With two possible exits at each seam, after ten transitions there are $2^{10}=1024$ possible transition sequences. If the gluing graph has the structure of a tree without merging branches, these sequences correspond to $1024$ distinct final Universes. Meanwhile, the particle's clock may register the same proper time along these different paths. Below we establish the conditions under which this coincidence is exact.
\par\medskip

We present arguments that, in addition to the entropy associated with the horizon, i.e., the Bekenstein--Hawking entropy, a black hole possesses another entropy associated with the central singularity.
In fact, we show that a physically spherically symmetric Schwarzschild black hole is described not only by its mass but also by a probability distribution on tree graphs, each vertex of which corresponds to a Kruskal spacetime. The singularity entropy is the Shannon entropy of a probability distribution on an ensemble of tree graphs.
\par\medskip

Note that another approach to extending Schwarzschild spacetime beyond the singularity by analytic continuation of the Schwarzschild metric is considered in~\cite{PSH}.
The black-to-white hole transition with a prescribed interior metric is discussed in~\cite{RM}. Related questions of semiclassical dynamics on branched spaces and quantum scattering at graph vertices are investigated in
\cite{ChernyshevShafarevich2014,
TolchennikovChernyshevShafarevich2010} and
\cite{CheonExnerTurek2011}.
\par\medskip

The idea of the emergence of new Universes inside black holes was considered in
\cite{FrolovMarkovMukhanov1989},
where the central singularity is replaced by a region of de Sitter spacetime on the basis of the limiting curvature hypothesis.
In~\cite{Frolov2022}, constraints on the growth of curvature are introduced into the gravitational field action. In the spherically symmetric model considered there, they modify the geometry of the interior of a black hole and make it possible to avoid the formation of a curvature singularity.
\par\medskip

Another approach was proposed in \cite{LukashStrokov2011}, where the notion of an integrable singularity was introduced, allowing radial geodesics to be continued from the black hole region to the white hole region.
\par\medskip

In contrast to these approaches, in the present work the original Kruskal metric is retained on each open sheet, while the singularity is used as the common boundary of several sheets. The nonuniqueness of the continuation of geodesics across such a boundary is described by a probabilistic law, leading to the notion of information entropy of the singularity.
\par\medskip

The paper is organized as follows.

In Section~2, a directed graph of Kruskal spacetime gluings is introduced, and the transition from a linear chain to a tree of possible geodesic continuations is considered. In Section~3, the geometry of Kruskal spacetime is described and coordinates are introduced in neighborhoods of its future and past singular boundaries.

In Section~4, the multisheet space obtained by identifying the singular boundaries is constructed, its local topology at branching points is investigated, and the existence of a continuous time function is established. In Section~5, Hamilton's equations of motion of a particle on individual sheets are formulated and the integrals of motion are defined.

In Section~6, the momentum transfer law from one sheet to another, based on reflection and the cotangent lift of the gluing map, is specified and its symplectic properties are investigated. In Section~7, the limit of this law as $r\to0$ is considered, and the existence of finite tangential phase-space data at the singular boundary is established. In Section~8, a regularized Hamiltonian is constructed, allowing motion to be continued through the singularity along a chosen route; the radial case is examined separately.

In Section~9, a theorem on the existence and uniqueness of a complete continuous geodesic flow along a prescribed route and on the absence of an accumulation of transitions in finite affine time is proved. In Section~10, the relation between the constructed dynamics and regularized billiards is established and convergence upon removal of the regulator is investigated.

In Section~11, a probabilistic law for choosing the next Universe is introduced, and the existence and uniqueness in law of the corresponding piecewise-deterministic Markov process are proved. In Section~12, the equivalence of different gluings of identical sheets under admissible coordinate transformations is investigated, and a theorem on the projection of all realizations of the random motion onto a single deterministic chain is proved. In particular, conditions under which the transition times are independent of the choice of branch are established.

In Section~13, the motion of a radial massive particle on an infinite tree is considered, the proper time between successive transitions through the singularity in the case of bound motion is calculated, and a probability measure on infinite paths is constructed.

In Section~14, the notion of information entropy of a singularity is introduced, its accumulation on a fixed tree is investigated, and ensembles of probabilistic trees are considered. The relation between branching entropy and the change in the entropy of an ensemble of particles is established, and its distinction from the Bekenstein--Hawking entropy is discussed.

In Section~15, a generalization of the proposed approach to the charged Reissner--Nordstr\"om black hole is considered, and a continuation of radial null geodesics reaching the central singularity is constructed. In Section~16, an analogous construction is investigated for the rotating Kerr black hole in the sector of equatorial geodesics reaching the ring singularity.

In the Conclusion, the main results of the work are formulated and open questions are discussed, in particular the physical justification of transition probabilities between Universes.

\section{From a chain to a tree}
Let $\mathcal T=(V,\mathcal A)$ be a countable connected tree. Orient it so that each vertex $v$ has exactly one predecessor and a finite nonempty set of successors $C(v)$. Denote $d_v=|C(v)|$. We are primarily interested in the case $d_v\ge2$ for all $v$. To construct such an orientation on an infinite $(d+1)$-regular tree, distinguish one end representing the past. From each vertex there is a unique ray leading to it. Declare the neighbor on this ray to be the predecessor and the remaining neighbors to be successors. Thus each page acquires a past, and a rooted tree of future continuations opens up from any initial page. For $d=1$, a two-sided chain is obtained.

\begin{figure}[htbp]\centering
\includegraphics[width=0.9\textwidth]
{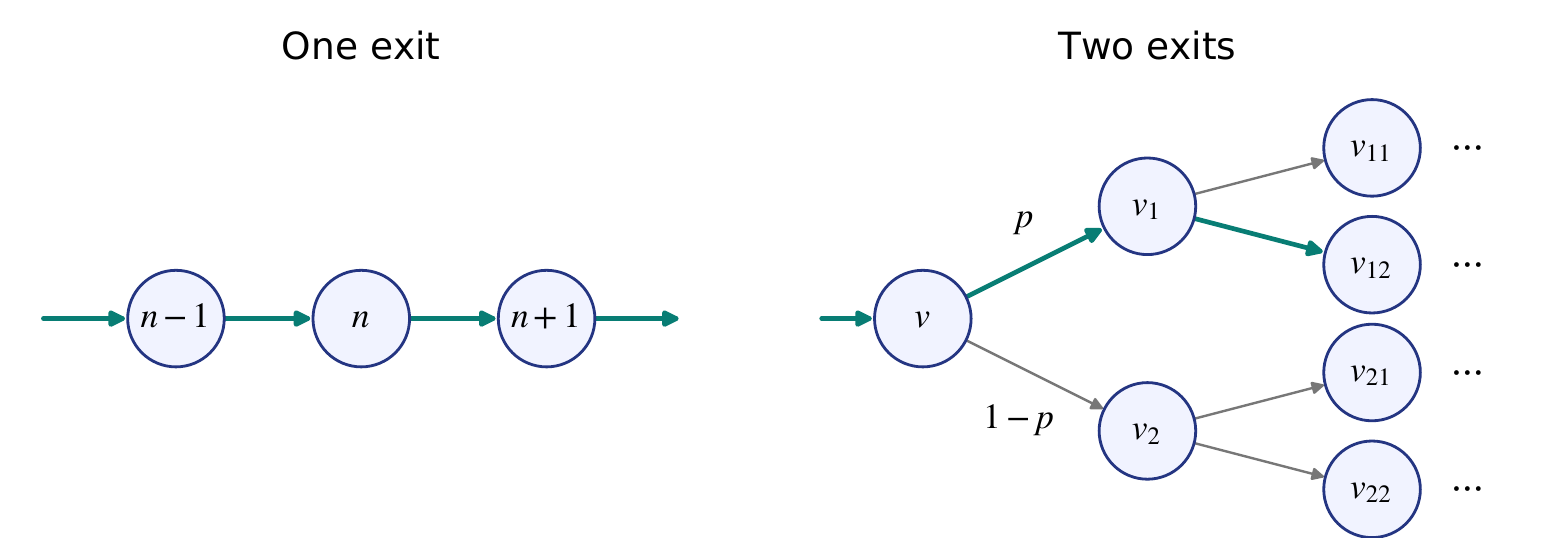}
\caption{Fragments of transition graphs. A vertex denotes a Kruskal spacetime. One route is highlighted. In the diagram on the right, both exits from $v$ originate at the same seam.}\label{fig:tree}
\end{figure}

Fix a vertex $o$ and define the height by $\ell(o)=0$, $\ell(w)=\ell(v)+1$ for $w\in C(v)$. The function is uniquely defined since there is exactly one simple path between any two vertices. The height determines the generation but, in the presence of branching, no longer determines the page.
\section{Kruskal spacetime and singular boundaries}
Set $G=c=1$ and $M>0$. The Schwarzschild metric takes the form
\begin{equation}\label{eq:schw_metric}
 ds^2=-A(r)\dd t^2+A(r)^{-1}\dd r^2+r^2\dd\Omega_2^2,
 \qquad A(r)=1-\frac{2M}{r}.
\end{equation}
The global Kruskal coordinates satisfy
\begin{align}
 ds^2&=F(r)(-\dd T^2+\dd X^2)+r^2\dd\Omega_2^2,
 & F(r)&=\frac{32M^3}{r}e^{-r/(2M)},\label{eq:kruskal_metric}\\
 X^2-T^2&=\Bigl(\frac r{2M}-1\Bigr)e^{r/(2M)}.\label{eq:kruskal_rel}
\end{align}
Increasing $T$ is taken to be the future direction on each open sheet. Spacetime is
\[
 \mathcal M=\{(T,X):T^2-X^2<1\}\times S^2.
\]
The interior regions $0<r<2M$ have two components, denoted by $b=+1$ (future, black hole) and $b=-1$ (past, white hole). In these regions set
\begin{equation}\label{eq:rho}
 \rho(r)=\sqrt{(1-r/(2M))e^{r/(2M)}},\qquad
 (T,X)=(b\rho\cosh\psi,\rho\sinh\psi).
\end{equation}
The formal boundary branches $r=0$ take the form
\begin{equation}\label{eq:branches}
 \Sg^{\pm}=\{(T,X)=(\pm\cosh\psi,\sinh\psi)\}\times S^2.
\end{equation}
Here $\omega\in S^2$ is an angular point and $h$ is the metric on the unit sphere; in a spherical chart $\omega=(\theta,\phi)$. Substituting~\eqref{eq:rho} into the metric gives
\begin{equation}\label{eq:collarmetric}
 ds^2=A(r)^{-1}\dd r^2-16M^2 A(r)\dd\psi^2+r^2 h_{AB}\dd\omega^A\dd\omega^B.
\end{equation}
In the future interior region $t=4M\psi$ up to a constant, and in the past region $t=-4M\psi$. This sign is essential for the energy transfer law.

\begin{figure}[htbp]
\centering
\includegraphics[width=0.4\textwidth]
{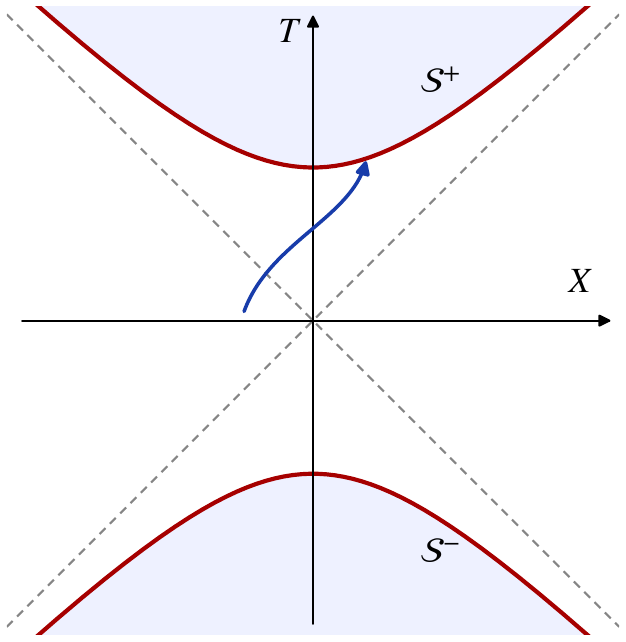}
\caption{Singular branches and horizons in the Kruskal plane. The arrow schematically indicates infall toward the future singularity; it is not a numerically calculated geodesic.}\label{fig:kruskal}
\end{figure}

\section{Geometry of the common singular boundary}
Retain the angular labels on the boundary by taking the topological space
\[
 \overline{\mathcal M}=\{T^2-X^2\leq 1\}\times S^2.
\]
It is not a metric completion, but a chosen space with boundary. In particular, the vanishing limiting area of a spherical orbit does not imply identification of its angular labels. Ordinary Kruskal charts are used at regular points. Near each branch we use the collar $(u,\psi,\omega)$, $u=\sqrt r\geq0$. Formula~\eqref{eq:rho} defines a homeomorphism of this collar onto a neighborhood of the corresponding boundary and smooth transitions to regular charts for $u>0$. This is how the smooth structure of the page with boundary is defined.

For each $v$, take such a page with the same $M$. For each edge $e=(v,w)$ set
\begin{align}
 g_e(\psi)&=\sigma_e\psi+\delta_e,\qquad
 \sigma_e\in\{1,-1\},\quad \delta_e\in\R,\label{eq:gmap}\\
 \varphi_e:\Sg_v^+&\longrightarrow\Sg_w^-,
 \quad(\psi,\omega)\longmapsto(g_e(\psi),\omega).\label{eq:gluebase}
\end{align}
Define the book with the quotient topology
\begin{equation}\label{eq:quot}
 \K_{\mathcal T}=\left(\bigsqcup_{v\in V}\overline{\mathcal M}_v\right)\big/\sim,
 \qquad q\sim\varphi_e(q)\quad(q\in\Sg_v^+,\ w\in C(v)).
\end{equation}
Here we take the equivalence relation generated by all the indicated pairs. Denote the image of $\Sg_v^+$ by $S_v$. Each of its points has $1+d_v$ representatives. In particular, two outgoing pages also meet at $S_v$. It is the graph of allowed transitions that is a tree. The graph of all pairwise intersections of the closed pages would contain triangles.

\begin{theorem}[On the branching of space]\label{th:geometry}
The book $\K_{\mathcal T}$ is Hausdorff and second countable. Near a point of $S_v$, it is locally homeomorphic to the product of $\R^3$ and a star of $1+d_v$ rays with a common origin. For $d_v>1$, it has no structure of a topological four-dimensional manifold at this point. On the book there exists a continuous time function for future-directed piecewise-causal curves that follow the arrows at transitions and do not move along the seams.
\end{theorem}
\begin{proof}
Take an open coordinate neighborhood $W\subset\R\times S^2$ on the incoming boundary of the seam. The union of the collars $0\le u<a<\sqrt{2M}$ over $W$ and over all $\varphi_e(W)$ is saturated. Using $\varphi_e^{-1}$ on the outgoing pages gives the stated star model. Different seams have disjoint neighborhoods of this kind because the two collars on each page lie in different interior regions. Points on the same seam are separated by choosing disjoint $W$. An interior point is separated from a seam by decreasing $a$. Ordinary charts and these neighborhoods with a countable choice of $W,a$ give a countable base.

The star is the cone over $1+d_v$ points. The link of a point in the product with $\R^3$ is obtained by taking the triple suspension of this discrete set. Thus the local homology group at $q\in S_v$ is
\[
 H_4(\K_{\mathcal T},\K_{\mathcal T}\setminus\{q\};\Z)
 \simeq\widetilde H_0(\{0,\ldots,d_v\};\Z)=\Z^{d_v}.
\]
For an interior point of a four-dimensional manifold it equals $\Z$, and for a boundary point it is zero.

On page $v$ set
\begin{equation}\label{eq:timefunc}
 \tau_v=\ell(v)+\frac12\left(1+\frac{T}{\sqrt{1+X^2}}\right).
\end{equation}
The values on $\Sg_v^+$ and each $\Sg_w^-$ coincide and equal $\ell(v)+1$. Inside the page, $\dot T\ge|\dot X|$ and $\dot T>0$ for a nonzero future-directed causal vector. Since $|TX|<1+X^2$, the derivative of $\tau_v$ is strictly positive. The functions glue to a continuous time function, ruling out closed curves of the indicated type.
\end{proof}

\subsection{Two pages along a chosen path}
We call a route a two-sided directed path $\gamma=(v_n)_{n\in\Z}$ with $\ell(v_n)=n$. Its pages form a subspace $\K_\gamma$. For local calculations denote $v_n,v_{n+1}$ by $n,n+1$ and the data of edge $(v_n,v_{n+1})$ by $g_n,\sigma_n,\delta_n$. On this pair alone we introduce a chart across the seam
\begin{equation}\label{eq:collar}
 (x,y,\omega)=\begin{cases}
 (-\sqrt r,\psi_n,\omega),& \text{on sheet }n,\\
 (+\sqrt r,g_n^{-1}(\psi_{n+1}),\omega),& \text{on sheet }n+1.
 \end{cases}
\end{equation}
At $x=0$ both expressions define the same point. In particular, $r=x^2$.

Together with the regular charts, it defines a smooth atlas on $\K_\gamma$, since transitions for $x\ne0$ are smooth. On the entire star, the positive value of $x$ must be supplemented by the label of the chosen edge.
\section{Hamilton's equations on the pages}
For timelike trajectories, the momenta are normalized by the mass. For null trajectories, choose a nonzero affine normalization. The Hamiltonian and canonical form on each open sheet are
\begin{align}
 H&=\frac12 g^{\mu\nu}p_\mu p_\nu
 =\frac{-p_T^2+p_X^2}{2F(r)}+\frac{L^2}{2r^2},\label{eq:Hkruskal}\\
 \vartheta&=p_\mu\dd q^\mu,\qquad \Omega=\dd\vartheta=\dd p_\mu\wedge\dd q^\mu,\qquad \iota_{X_H}\Omega=-\dd H,\label{eq:sympl}
\end{align}
where $L^2=h^{AB}p_Ap_B$ is the squared angular momentum. Dots denote derivatives with respect to the affine parameter $\lambda$. Thus $p_T=-F\dot T$, $p_X=F\dot X$.

In the collar coordinates~\eqref{eq:rho}
\begin{equation}\label{eq:Hcollar}
 2H=A p_r^2-\frac{p_\psi^2}{16M^2 A}+\frac{L^2}{r^2}.
\end{equation}
Consider the mass shell $2H=-\kappa$, where $\kappa=1$ for normalized timelike geodesics and $\kappa=0$ for nonzero null geodesics. The Killing vector $\partial_t=(X\partial_T+T\partial_X)/(4M)$ gives the integral
\begin{equation}\label{eq:Energy}
 E=-\frac{Xp_T+Tp_X}{4M}=-\frac{b p_\psi}{4M}.
\end{equation}
On a page, $E$, angular momentum, and $H$ are conserved. In particular,
\begin{align}
 \dot r&=A p_r, & \dot\psi&=-\frac{p_\psi}{16M^2 A},\label{eq:vel1}\\
 \dot r^2&=D(r):=E^2-A(r)\left(\kappa+\frac{L^2}{r^2}\right),
 & \dot\omega^A&=\frac{h^{AB}p_B}{r^2}.\label{eq:radial}
\end{align}
For causal geodesics at $0<r<2M$, $D>0$, except for the excluded zero data $E=L=\kappa=0$. On the future branch, $r$ strictly decreases, and on the past branch it increases in the future direction. Therefore intersections with the sections $r=\eps$ are transverse.

\section{Momentum prescription at the singularity}
\subsection{Reflection and the cotangent lift}
Consider the surface $r=\eps$, $0<\eps<2M$. Put $N^\mu=\sqrt{-A}\,(\partial_r)^\mu$ in coordinates~\eqref{eq:collarmetric}. This is a unit timelike normal to the surface $r=\eps$. Its sign is immaterial for reflection. Reflection is given by the formula
\begin{equation}\label{eq:reflection}
 u_{\rm refl}=u_{\rm in}+2g(u_{\rm in},N)N.
\end{equation}
In the Kruskal plane it coincides with the formula $u+2\eta(u,n)n$ for $\eta(n,n)=-1$, since the conformal factor cancels when the normal is normalized with respect to the metric. In covector notation,
\begin{equation}\label{eq:reflectp}
 p_{\rm refl}=p_{\rm in}+2p_{\rm in}(N)N^\flat,
 \qquad (p_r,p_\psi,p_A)\longmapsto(-p_r,p_\psi,p_A).
\end{equation}
Thus reflection preserves the norm but by itself reverses the future orientation of a causal vector. Reflection within a single page cannot be regarded as future-directed motion without an additional transformation.

Extend the boundary map~\eqref{eq:gluebase} into the collar: $f_n(r,\psi,\omega)=(r,g_n(\psi),\omega)$, with the source collar on the future branch and the target collar on the past branch. Its cotangent lift is
\begin{equation}\label{eq:cotangent}
 q'=f_n(q),\qquad p'=(Df_n(q)^{-1})^T p.
\end{equation}
It preserves $\vartheta$ and $\Omega$ as a map between the full cotangent bundles. Since $\sigma_n^2=1$, $f_n$ is an isometry of the regular collars~\eqref{eq:collarmetric} reversing time orientation. Composition with reflection~\eqref{eq:reflectp} reverses this orientation twice. Hence the final vector is future-directed on the next page, where the future likewise corresponds to increasing $T$.

\subsection{Explicit transfer formula between two sheets}
Use the notation $+$ for the outgoing future branch of page $n$ and $-$ for the incoming past branch of page $n+1$. Combining~\eqref{eq:reflectp} and~\eqref{eq:cotangent}, we obtain the principal rule of the paper:
\begin{equation}\label{eq:match}
\begin{aligned}
 r_-&=r_+=\eps, &\psi_-&=g_n(\psi_+), &\omega_-&=\omega_+,\\
 p_{r,-}&=-p_{r,+}, &p_{\psi,-}&=\frac{p_{\psi,+}}{g_n'(\psi_+)}=\sigma_n p_{\psi,+},
 &p_{A,-}&=p_{A,+}.
 \end{aligned}
\end{equation}
In the last formula, equality of angular covectors is understood geometrically at the same point of the sphere. In particular, only the normal momentum is reflected, and all tangential covectors are transferred according to the original boundary identification.

Write the prescription directly for the Kruskal momenta. Let $\psi=\psi_+$, $\psi'=g_n(\psi)$, and denote
\begin{align}
 a&=\cosh\psi\,p_{T,+}+\sinh\psi\,p_{X,+},\label{eq:a}\\
 c&=\sinh\psi\,p_{T,+}+\cosh\psi\,p_{X,+}.\label{eq:c}
\end{align}
Here $p_{r,+}=\rho'(r)a$ and $p_{\psi,+}=\rho c$. On the past branch the corresponding combinations equal $-\cosh\psi'\,p_{T,-}+\sinh\psi'\,p_{X,-}$ and $-\sinh\psi'\,p_{T,-}+\cosh\psi'\,p_{X,-}$. The first must equal $-a$, and the second $\sigma_n c$. Solving the system, we find
\begin{equation}\label{eq:kruskal_match}
\begin{pmatrix}p_{T,-}\\p_{X,-}\end{pmatrix}
 =\begin{pmatrix}\cosh\psi'&\sigma_n\sinh\psi'\\
 \sinh\psi'&\sigma_n\cosh\psi'\end{pmatrix}
\begin{pmatrix}\cosh\psi&\sinh\psi\\\sinh\psi&\cosh\psi\end{pmatrix}
 \begin{pmatrix}p_{T,+}\\p_{X,+}\end{pmatrix}.
\end{equation}
For the shift $g_n(\psi)=\psi+\delta_n$, both matrices have determinant $1$, and their product is a Lorentz boost with parameter $2\psi+\delta_n$. For $g_n(\psi)=-\psi+\delta_n$, the product is the composition of a boost and a spatial reflection. In both cases $-p_{T,-}^2+p_{X,-}^2=-p_{T,+}^2+p_{X,+}^2$.

In Kruskal coordinates the map $f_n$ takes the form
\begin{equation}\label{eq:boostglue}
 \binom{T'}{X'}=
 \begin{pmatrix}-\cosh\delta_n&-\sigma_n\sinh\delta_n\\
 \sinh\delta_n&\sigma_n\cosh\delta_n\end{pmatrix}\binom{T}{X}.
\end{equation}
Its cotangent lift alone is insufficient for~\eqref{eq:match}: it leaves $p_r$ unchanged and hence preserves the direction of decreasing $r$. On the past branch this would be backward motion in time. It is the reflection of the normal component that eliminates this discrepancy.

\subsection{Integrals of motion and symplectic structure}
From~\eqref{eq:match} and~\eqref{eq:Hcollar} it follows directly that
\begin{equation}\label{eq:conserve}
 H_-=H_+,\qquad L_-^2=L_+^2,\qquad E_-=-\sigma_n E_+.
\end{equation}
Thus the mass, total angular momentum for the identity gluing of the sphere, and $|E|$ are conserved. For a shift, the sign of the energy relative to the same global Schwarzschild Killing vector on each copy changes. For $\sigma_n=-1$, $E$ itself is conserved. One may also define a global piecewise integral $\mathcal E=\eta_n E$ on page $n$, where $\eta_0=1$, $\eta_{n+1}=-\sigma_n\eta_n$; then $\mathcal E_-=\mathcal E_+$ for every admissible $g_n$. The sign change of $E$ in~\eqref{eq:conserve} should not be identified with a reversal of the future orientation determined by $T$.

Denote by $\Gamma_{n,\eps}^{\pm}$ the section of the mass shell~\eqref{eq:Hkruskal} over $r=\eps$ in the corresponding interior region with future-directed momenta. By transversality, the normal momentum is uniquely specified by the tangential data and the choice of branch:
\begin{equation}\label{eq:root}
 p_r=\begin{cases}-\sqrt{D(r)}/A(r),&b=+1,\\
 +\sqrt{D(r)}/A(r),&b=-1.
 \end{cases}
\end{equation}
The sections are parametrized by $(\psi,\omega,p_\psi,p_A)$, with the zero covector excluded in the massless case. The restrictions of $\vartheta$ and $\Omega$ are
\begin{equation}\label{eq:sectionform}
 \vartheta_{\Gamma}=p_\psi\dd\psi+p_A\dd\omega^A,\qquad \Omega_{\Gamma}=\dd\vartheta_{\Gamma}.
\end{equation}
They do not contain $p_r$. Substitution of~\eqref{eq:match} shows that $R_{n,\eps}^*\vartheta_{\Gamma^-}=\vartheta_{\Gamma^+}$, where $R_{n,\eps}:\Gamma_{n,\eps}^+\to\Gamma_{n+1,\eps}^-$ is the collision rule. Hence $R_{n,\eps}$ is a symplectomorphism. Reflection of the normal momentum on the full cotangent bundle at a fixed point need not be symplectic; what has been proved is preservation of the form on transverse mass-shell sections. The ordinary Hamiltonian transport between two transverse sections is also symplectic: the additional term arising in differentiation of the time of reaching the section is directed along $X_H$, which lies in the kernel of the restriction of $\Omega$ to the mass shell.

\begin{figure}[htbp]
\centering
\includegraphics[width=0.8\textwidth]
{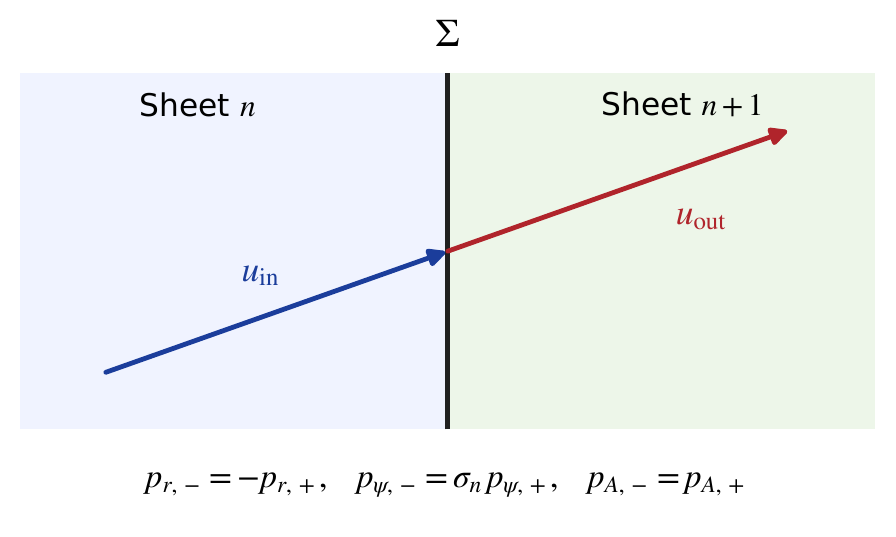}
\caption{Intersheet reflection in compatible collar coordinates. The direction of motion across the seam remains future-directed; the radial coordinate decreases on the left and increases on the right. Vectors are shown schematically, not as finite four-velocity values at $r=0$.}\label{fig:reflection}
\end{figure}

\section{Limit of the reflection law at \texorpdfstring{$r=0$}{r=0}}
One cannot simply substitute $r=0$ into~\eqref{eq:kruskal_match} as an equality of finite covectors. From~\eqref{eq:rho}, $\rho'= -r e^{r/(2M)}/(8M^2\rho)$, so that $\rho'\sim-r/(8M^2)$. From~\eqref{eq:root}, we have three regimes on the branch approaching the seam:
\begin{equation}\label{eq:asympr}
 |p_r|\sim\begin{cases}
 L/(\sqrt{2M}\sqrt r), &L>0,\\
 \sqrt{r/(2M)}, &L=0,\ \kappa=1,\\
 |E|r/(2M), &L=0,\ \kappa=0.
 \end{cases}
\end{equation}
Here $L=\sqrt{L^2}$ and in the last line $E\ne0$. Thus $|a|=|p_r/\rho'|$ is respectively of orders $r^{-3/2}$, $r^{-1/2}$, and $1$; $c=p_\psi/\rho$ always has a finite limit.

The tangential data $(\psi,\omega,p_\psi,p_A)$ have finite limits. Indeed, $p_\psi$ is constant, the spherical velocity relative to $r$ has norm $L/(r^2\sqrt D)$, and $|\dd\psi/\dd r|=|p_\psi|/(16M^2|A|\sqrt D)$. For $L>0$, from~\eqref{eq:radial} we obtain $\sqrt D\sim\sqrt{2M}Lr^{-3/2}$; the angular velocity relative to $r$ is of order $r^{-1/2}$ and is integrable. The angular covector is parallel transported along a spherical geodesic of finite length. For $L=0$, the angular point is constant. The derivative of $\psi$ with respect to $r$ is integrable in all three cases. This implies the existence of the boundary map on the limiting tangential data:
\begin{equation}\label{eq:boundaryR}
 R_{n,0}:(\psi,\omega,p_\psi,p_A)\longmapsto
 (g_n(\psi),\omega,\sigma_n p_\psi,p_A).
\end{equation}
It preserves the form~\eqref{eq:sectionform}. Define additional normal momentum data in the chart~\eqref{eq:collar} across the seam: $P=2x p_r$, $p_y=p_\psi$ on the left and $p_y=\sigma_n p_\psi$ on the right. Then
\begin{equation}\label{eq:regularmatch}
 P_-=P_+,\qquad p_{y,-}=p_{y,+},\qquad p_{A,-}=p_{A,+}
\end{equation}
on the corresponding sections $x=\mp\sqrt\eps$. For $L>0$, we have $P\to-\sqrt{2/M}\,L$ from both sides for a future-directed trajectory; for $L=0$, its limit is zero.

\section{Regularized Hamiltonian}
In the chart~\eqref{eq:collar} across the seam the canonical one-form is $P\dd x+p_y\dd y+p_A\dd\omega^A$. Put $B=2M-x^2>0$. For $x\ne0$, multiplication of the mass-shell constraint by $r^2=x^4$ gives
\begin{equation}\label{eq:Kreg}
K_\kappa=r^2(H+\kappa/2)
 =\frac12\left(-\frac{B}{4}P^2+L^2+\kappa x^4+\frac{x^6p_y^2}{16M^2 B}\right).
\end{equation}
The right-hand side is smooth at $x=0$ and agrees on both sheets by virtue of~\eqref{eq:regularmatch}. Together with the expression $r^2(H+\kappa/2)$ away from the seams, it defines a smooth Hamiltonian on $T^*\K_\gamma$. On the shell $K_\kappa=0$ for $r>0$ we have
\begin{equation}\label{eq:timechange}
 X_{K_\kappa}=r^2X_H,\qquad \frac{\dd\lambda}{\dd s}=r^2,
\end{equation}
where $s$ is the parameter of the regularized flow. At $x=0$ and $L>0$, the future branch is determined by the condition
\begin{equation}\label{eq:transverse}
 P=-\sqrt{2/M}\,L,\qquad
 \frac{\dd x}{\dd s}=\partial_P K_\kappa\big|_{x=0}=-\frac M2P>0.
\end{equation}
Consequently, the field is smooth and transverse to the seam. The standard existence and uniqueness theorem for a smooth field gives a unique trajectory through each such boundary state. On regular segments, Hamilton's equations for $H$ hold. Equations~\eqref{eq:regularmatch} relate the one-sided limits as $x\to0$. For finite $\eps$, motion through the region $|x|<\sqrt\eps$ takes nonzero affine time and generally changes the tangential coordinates. The reparametrization~\eqref{eq:timechange} is strictly monotone despite its vanishing derivative at the isolated crossing instant. Near this instant, $x$ is proportional to $s-s_0$ to first order, and $\lambda-\lambda_0$ is of order $(s-s_0)^5$. In particular, $r$ is of order $|\lambda-\lambda_0|^{2/5}$. In general, the original affine parameter does not make the curve smooth at the seam.

\subsection{Radial trajectories and a unified model of boundary states}
For $L=0$, the condition $K_\kappa=0$ at $x=0$ gives $P=0$. The field $X_{K_\kappa}$ vanishes there, so~\eqref{eq:Kreg} does not give a transverse radial crossing. This gap cannot be filled by formally applying the smooth flow theorem. We use reduction of the mass-shell constraint with respect to the monotone coordinate $x$ (in the future direction). Solving for $P$ yields $P=-\mathcal H_x$, where
\begin{equation}\label{eq:reduced}
 \mathcal H_x(y,\omega,p_y,p_A)=\frac{2}{\sqrt B}
 \sqrt{L^2+\kappa x^4+\frac{p_y^2 x^6}{16M^2 B}}.
\end{equation}
For $x\ne0$ this is a time-dependent Hamiltonian with time $x$ on $T^*(\R\times S^2)$, with equations $\dd q/\dd x=\partial_p\mathcal H_x$, $\dd p/\dd x=-\partial_q\mathcal H_x$, where $q=(y,\omega)$. Indeed, differentiating the equality $K_\kappa(x,q,-\mathcal H_x,p)=0$ with respect to $p,q$ and dividing Hamilton's equations by $\dd x/\dd s=\partial_P K_\kappa$ gives these formulas. The canonical one-form on the constraint is $p_y\dd y+p_A\dd\omega^A-\mathcal H_x\dd x$.

In the invariant radial sector $p_A=0$ the angular point is fixed; $y,p_y$ remain. In the massive and massless cases, respectively, we have
\begin{align}
 \mathcal H_x^{\rm rad,1}&=\frac{2x^2}{B}\sqrt{2M+(E^2-1)x^2},\\
 \mathcal H_x^{\rm rad,0}&=\frac{2|x|^3 |E|}{B},\qquad E^2=p_y^2/(16M^2).
\end{align}
In the massless radial case, $p_y\ne0$ for a nonzero trajectory reaching the seam. These functions and their derivatives with respect to $y,p_y$ are continuous at $x=0$ and depend smoothly on the radial phase-space data in the admissible sectors. The equations $\dd p_y/\dd x=0$, $\dd y/\dd x=\partial_{p_y}\mathcal H_x^{\rm rad,\kappa}$ are uniquely integrated through $x=0$ preserving $y,p_y,\omega$. This is precisely~\eqref{eq:boundaryR}. The affine parameter is recovered by the formula
\begin{equation}\label{eq:affine}
 \frac{\dd\lambda}{\dd x}=\frac{4x^4}{B\mathcal H_x}=\frac{2|x|}{\sqrt{D(x^2)}}\quad (x\ne0).
\end{equation}
For radial motion, the right-hand side is of order $x^2$ for a massive particle and $|x|$ for a massless particle. Hence it is integrable, and its integral is strictly increasing through zero. We obtain respectively $r\asymp|\lambda-\lambda_0|^{2/3}$ and $r=|E||\lambda-\lambda_0|$ locally. No finite waiting interval at the seam is included in the definition of the motion.

\section{Motion along a chosen route}
For the proof, restrict attention to $\K_\gamma$.
The phase space for fixed $\kappa\in\{0,1\}$ consists of the future-directed mass shell on the open pages (with zero covectors excluded for $\kappa=0$) and the boundary states~\eqref{eq:boundaryR}. In the collar it is parametrized by $(x,y,\omega,p_y,p_A)$, where $P=-\mathcal H_x$; for $\kappa=0$, $p_y=p_A=0$ is excluded in the collar. At $x=0$ the corresponding limiting value of $P$ is used. The topology is given by these charts and the ordinary topology of the mass shell on the open pages. This space is Hausdorff because the argument with disjoint collars from the first theorem carries over to the phase-space charts. It is not identified with the entire zero level set $K_\kappa=0$ at the seam.

\begin{theorem}[On the piecewise-smooth Hamiltonian flow of geodesics]\label{th:flow}
On each route, for any family~\eqref{eq:gmap}, the law~\eqref{eq:boundaryR} with an immediate transition to the adjacent page defines a unique complete continuous flow on the phase space described above. Its trajectories on the open sheets are causal geodesics with affine parameter $\lambda$. Intersheet transitions do not accumulate in finite affine time. The mass-shell constraint, angular momentum, and $|E|$ are preserved. The boundary law is symplectic. For a fixed finite sequence of transitions, transport between transverse sections is symplectic in the sector $L>0$ and separately in the radial reduction at a fixed angular point.
\end{theorem}
\begin{proof}
\emph{Local construction.} On open sheets the ordinary theorem for Hamilton's equations applies. Upon reaching $r=0$, the limit of the tangential data exists by the preceding estimates. The rule~\eqref{eq:boundaryR} is unambiguous and invertible. For $L>0$, existence and uniqueness across the seam follow from~\eqref{eq:transverse}; for $L=0$, from the explicit radial reduction. Indeed, conservation of $L^2$ and its zero trace at the seam preclude a radial trajectory from emerging into the sector $L>0$. Smoothness means smoothness on segments without collisions and, for $L>0$, in regularized time near the seam; smoothness in the original affine time at the collision point is not asserted.

\emph{Continuous dependence.} Away from the seam and in the sector $L>0$, this follows from the smooth Hamiltonian problem and the strictly monotone time reparametrization. Let us also check the passage to radial data. For $x\ne0$ the reduced Hamiltonian depends only on $p_y,L^2$, and $x$. Angular motion follows the geodesic flow on the unit sphere with a scalar reparametrization; the norm of its angular velocity in $x$ is at most $2/\sqrt B$ by~\eqref{eq:reduced}. Likewise the angular covector is parallel transported, and the velocity of $y$ equals $\partial_{p_y}\mathcal H_x$ and is locally uniformly bounded. For $x\ne0$, velocities depend continuously on the admissible data. Integrating yields continuous dependence of the passage through the collar, including radial trajectories, by the dominated convergence theorem (at the angular point one may use spherical geodesics or the embedding $S^2\subset\R^3$). In~\eqref{eq:affine}, for $\kappa=1$ the integrand is bounded by $C x^2$, for $\kappa=0$ near radial data with $|p_y|>0$ by $C|x|$, and for $L>0$ by $C x^4$. The constants are chosen in small neighborhoods of the respective data. The affine-time integrals are continuous, and their strictly increasing inverse functions depend continuously on the data locally. This proves continuity of the phase flow at the seam as well. Smooth phase-space dependence simultaneously across all radial and nonradial data is not required.

\emph{Absence of other finite-time endpoints.} If a geodesic remains on one sheet, formula~\eqref{eq:radial} bounds $|\dot r|$ for $r\ge a>0$; escape to $r=\infty$ in finite time is impossible. We prove that for $a\le r\le b_0<\infty$ no other finite-time endpoints exist, including at the horizons. Introduce $U=T-X$, $V=T+X$, $UV=\xi(r)=(1-r/(2M))e^{r/(2M)}$ and $c(r)=1/\xi'(r)$, smooth for $r>0$. The metric takes the form $-F\dd U\dd V+r^2h$. From the energy integral and differentiation of $UV=\xi(r)$ it follows that
\[
 V\dot U-U\dot V=8ME/F,\qquad V\dot U+U\dot V=\xi'(r)\dot r.
\]
Hence both combinations $V\dot U,U\dot V$ are bounded for $r$ in the given compact interval. The geodesic equations for $U,V$ take the form
\begin{align*}
 \ddot U&=-c\frac{F'}{F}(V\dot U)\dot U-\frac{2cL^2}{Fr^3}U,\\
 \ddot V&=-c\frac{F'}{F}(U\dot V)\dot V-\frac{2cL^2}{Fr^3}V.
\end{align*}
The coefficients in these equations, linear along the given trajectory, are bounded. Gronwall's estimate bounds $U,V,\dot U,\dot V$ on any finite interval. The spherical point and its velocity likewise remain in a compact part of the tangent bundle of the sphere. Thus the state cannot leave every compact subset of regular phase space, and the ODE continuation theorem rules out a finite-time endpoint. If, on the other hand, $\inf r=0$ at a finite limiting time, the trajectory in the corresponding interior collar is monotone in $r$ (and similarly in backward time); it reaches the seam with the boundary data established above and is continued.

\emph{Absence of accumulation.} On each page a causal curve emerging from the past singularity has strictly increasing $r$ in the white hole region. To subsequently reach the future singularity, it must leave this region and hence cross each level $0<a<b_1<2M$ at least once in the direction of increasing $r$. From~\eqref{eq:radial} and~\eqref{eq:conserve} the same positive lower bound for the time between collisions follows for the entire trajectory:
\begin{equation}\label{eq:gap}
 \Delta\lambda\ge\int_a^{b_1}\frac{\dd r}{\sqrt{E^2-A(r)(\kappa+L^2/r^2)}}>0.
\end{equation}
It depends on the initial integrals, but not on the sheet number or $\delta_n,\sigma_n$. For a trajectory that never reaches the next seam, the estimate is unnecessary. The zero combination $E=L=\kappa=0$ is possible for nonzero null motion along a horizon, but not for crossing interior regions and seams. The same estimate applies in the reverse direction. Successive continuation gives a complete flow over the entire $\lambda$ axis; uniqueness and autonomy give the group property. In neighborhoods with a fixed finite number of crossings, continuity follows from the local construction, and for a finite $\lambda$ interval the number of transitions is locally bounded by~\eqref{eq:gap} and continuity of the integrals. If the endpoint of the interval lies at the seam itself, phase-space charts across the seam are used.

\emph{Symplecticity.} Formulas~\eqref{eq:sectionform} and~\eqref{eq:boundaryR} prove that each boundary transition is symplectic. Ordinary transport between transverse sections preserves the form by the property of Hamiltonian flow proved above. In the sector $L>0$, transport through the physical seam is also transport by the smooth field $X_{K_\kappa}$ on the zero level set and hence preserves the form. In the radial sector, the reduced equations give canonical transport of $(y,p_y)$ with a fixed spherical point. At $x=0$, the function~\eqref{eq:reduced} is proportional to $L=\sqrt{h^{AB}p_Ap_B}$. Thus at the boundary of the radial sector the argument gives continuity of the full transport, but not differentiability.
\end{proof}
\section{Connection with regularized billiards}
Along a fixed route, for given $\eps$, remove $r<\eps$ from each page and glue the surfaces $r=\eps$ according to~\eqref{eq:gluebase}. In the phase-space model the intersheet transition is specified by~\eqref{eq:match}. The same proofs of transversality, uniqueness, and conservation of the integrals apply here without Hamiltonian regularization. For $0<\eps<a$, the lower bound~\eqref{eq:gap} is independent of $\eps$.

When removing the regulator, the tangential data are compared, rather than the divergent components $p_T,p_X$. In the chart across the seam, the regularized transition from $x=-\sqrt\eps$ to $x=\sqrt\eps$ preserves the tangential data; the actual limiting flow through this region changes them by an amount tending to zero owing to integrability of the velocities in~\eqref{eq:reduced}. The passage time tends to zero by~\eqref{eq:affine}. Therefore for a finite number of transverse transitions we obtain convergence of tangential event data, transition times, and trajectories on compact regular segments by continuous dependence between sections and induction. This is a specific classical result; by itself it says nothing about infinite intervals, other laws $g_n$, or wave operators.

\section{Probabilistic continuation law}
Return to the entire tree. We shall write the state on $S_v$ in the coordinates of the incoming page $v$:
\[
 z=(\psi,\omega,p_\psi,p_A)\in B_v=T^*(\R\times S^2).
\]
In the null case the zero section is removed from $B_v$. Construct the phase space $\mathcal P$ from the open mass shells and one copy of $B_v$ for each seam. In a neighborhood of a seam take a star with tangential data brought to the incoming coordinates via $R_e^{-1}$, where $R_e$ denotes~\eqref{eq:boundaryR} for edge $e$. As in Theorem~\ref{th:geometry}, these charts give a Hausdorff, second-countable topology.

\begin{definition}
The law for choosing a Universe is specified by Borel functions
\begin{equation}\label{eq:prob}
 p_{vw}:B_v\longrightarrow[0,1],\qquad
 \sum_{w\in C(v)}p_{vw}(z)=1.
\end{equation}
Upon reaching $S_v$ with data $z$, the conditional probability of choosing $w$, given the entire known past history, is $p_{vw}(z)$. The particle immediately emerges on page $w$ with data $R_{(v,w)}z$.
\end{definition}

Distinguish the common point of the seam from the possible directions of exit from it. The transition kernel on the set of \emph{labeled} outgoing data takes the form
\begin{equation}\label{eq:kernel}
 Q_v(z,\cdot)=\sum_{w\in C(v)}p_{vw}(z)\,
 \delta_{(w,R_{(v,w)}z)}(\cdot),
\end{equation}
where $\delta$ with a state subscript denotes the Dirac measure. If the label is forgotten at the seam itself, all atoms coincide in $\mathcal P$. Immediately after the transition, their images belong to different open sheets.

\begin{theorem}[On random continuation of a geodesic]\label{th:law}
For every initial state and law~\eqref{eq:prob}, there exists a unique in distribution Markov process $(Z_t)_{t\ge0}$ continuous in $\mathcal P$, where $t$ denotes the increment of the affine parameter. On open pages it follows the geodesic equations, and at seams it obeys~\eqref{eq:kernel} without waiting. Only a finite number of choices take place on each finite interval. Each realization preserves $\kappa,L^2,|E|$.

Let the first seam reached be $S_{v_0}$. For an admissible sequence of the first $N$ exits $v_1,\ldots,v_N$ we have
\begin{equation}\label{eq:cylinder}
 \mathbb P(v_1,\ldots,v_N\mid Z_0)
 =\prod_{j=0}^{N-1}p_{v_jv_{j+1}}(z_j),
\end{equation}
where $z_j$ is computed along the indicated path. If a required crossing does not occur, the probability of this event is zero.
\end{theorem}
\begin{proof}
Order the finite sets $C(v)$ and take independent random variables $U_0,U_1,\ldots$ uniformly distributed on $[0,1)$. Up to the first seam apply Theorem~\ref{th:flow}. At the $j$th step, partition $[0,1)$ into half-open intervals of lengths $p_{v_jw}(z_j)$ in the chosen order. The variable $U_j$ determines the exit. From the corresponding data on the past branch of the next page, the solution is again unique up to the next seam. If no further seam is encountered, motion continues indefinitely on this page. In particular, infinitude of the tree does not require every trajectory to make infinitely many choices.

Let us establish measurability of the construction. For a fixed sheet, choose any route passing through it. Reaching the future seam from an interior point in time no greater than $t$ is equivalent to the flow on this route reaching the level $\tau\ge\ell(v)+1$ by time $t$. This is a Borel condition by continuity of the flow and~\eqref{eq:timefunc}. Starting from the exit state on $w$, similarly use the level $\ell(w)+1$. The value of the flow at the finite hitting time is measurable as a composition with the measurable time. The routes for this verification can be chosen in advance, since the edge set is countable.

Estimate~\eqref{eq:gap} is the same for all choices given fixed initial integrals. Therefore the recursion determines the trajectory on every finite interval. Continuity at the transition point follows from the phase-space gluing. Conservation of the integrals follows from~\eqref{eq:conserve}.

At the very instant of reaching a seam, take the incoming data before the choice as the state. Only the current state and the as yet unused independent variables are used for the future. This proves the Markov property at deterministic times, including times of arrival at the seam. Successive conditional multiplication gives~\eqref{eq:cylinder}. The probabilities of all finite histories and uniqueness of the motion between choices determine the law of the whole process.
\end{proof}

Thus the operators $P_tf(a)=\mathbb E_a f(Z_t)$ on bounded Borel functions satisfy $P_{s+t}=P_sP_t$ and $P_t1=1$. This is an example of piecewise-deterministic Markov dynamics with forced boundary transitions~\cite{Davis}. If two exits with positive probabilities are available from one state, the initial data no longer determine a unique future trajectory. In contrast, the preceding page is uniquely determined by the interior state upon backward crossing. Such recovery of the path does not in itself invert the averaging $P_t$.

\subsection{When is the choice equiprobable?}
Suppose that, for fixed incoming data $z$, the symmetry group of the model preserves $z$ and acts transitively on the exits. If the choice law is invariant under this group, then
\[
 p_{vw}(z)=\frac{1}{d_v}\qquad(w\in C(v)).
\]
Indeed, any pair of exits is related by a symmetry, so their probabilities are equal and the sum of all probabilities is one. This condition is realized, for example, on a homogeneous tree with identity gluings, if all permutations of identical subtrees are allowed and the choice law preserves these symmetries. If the exits split into several orbits, symmetry requires equality of probabilities only within each orbit. It then suffices to specify the total weights of the orbits to define the law. In particular, an unequal-probability choice between two geometrically identical exits requires distinguishing them in the transition law itself.

\subsection{Distribution of a particle flux at the seam}
Let the incoming data have density $f_v$ with respect to the canonical measure $\dd\mu=|(\dd\vartheta_\Gamma)^3|/3!$ on the section. For any measurable region $A$ of the outgoing copy we have
\[
 \int_A f_w^{\rm out}\,\dd\mu
 =\int_{R_e^{-1}A}p_{vw} f_v\,\dd\mu,\qquad
 f_w^{\rm out}=(p_{vw}f_v)\circ R_e^{-1}.
\]
The second equality follows from the symplecticity of $R_e$. Summing over the exits yields
\[
 \sum_{w\in C(v)}\int f_w^{\rm out}\,\dd\mu=\int f_v\,\dd\mu.
\]
Consequently, canonicality concerns each individual transition, whereas conservation of total probability concerns the entire collection of exits.

\section{Equivalence of gluings and projection onto a chain}
\begin{theorem}[On the projection of all realizations]\label{th:equiv}
With an independent choice of the origin of Schwarzschild time on each page, all $\delta_e$ can be eliminated simultaneously. If interchange of the two exterior regions on each page is also allowed, all $g_e$ can be reduced to identity maps.

After such a matching of coordinates, identify the pages of equal height. The resulting projection $\Pi$ onto the phase space of the two-sided linear book with identity gluings satisfies, for each realization,
\begin{equation}\label{eq:projection}
 \Pi Z_t=\Phi^t_{\rm lin}(\Pi Z_0),
\end{equation}
where $\Phi^t_{\rm lin}$ is the flow of Theorem~\ref{th:flow} on the chain. In particular, for a fixed initial state, the number of transitions in any time interval and all the transition times are independent of the random choice.
\end{theorem}
\begin{proof}
On sheet $v$ apply the isometry
\[
 T'=T\cosh\alpha_v+X\sinh\alpha_v,\qquad
 X'=X\cosh\alpha_v+T\sinh\alpha_v .
\]
It follows from~\eqref{eq:rho} that $\psi_v^{+\prime}=\psi_v^++\alpha_v$,
$\psi_v^{-\prime}=\psi_v^--\alpha_v$. Hence on edge $e=(v,w)$
\[
 \delta'_e=\delta_e-\sigma_e\alpha_v-\alpha_w .
\]
Set $\alpha_o=0$. The equality $\alpha_w=\delta_e-\sigma_e\alpha_v$ allows the unknown parameter at either endpoint of an edge to be found from the known parameter at the other endpoint. Along the unique path from $o$ to each vertex, this gives a consistent solution even for vertices in the past of $o$. Boundedness of the family of shifts is not required. Subsequently the substitution $X'_v\mapsto\chi_v X'_v$ with $\chi_v=\pm1$ changes the sign of the gluing to $\chi_w\sigma_e\chi_v$. Choosing $\chi_o=1$ and $\chi_w=\sigma_e\chi_v$ gives the required normalization.

The isometries preserve $r$, time orientation, normal reflection, and the affine parameter. Their cotangent lifts conjugate the transfer rules. In normalized coordinates $\Pi$ replaces $v$ by $\ell(v)$ and preserves the remaining coordinates and momenta. At the seam, the projection is well defined because all gluings are identities. On each page the projection satisfies the same equations, and at the instant of choice all exits have the same image on the next page of the chain. Uniqueness in Theorem~\ref{th:flow} gives~\eqref{eq:projection}.
\end{proof}

Under the coordinate transformation $z'=F_vz$ on the incoming section, the choice law must also be transported, by setting $p'_{vw}(F_vz)=p_{vw}(z)$. If the origins of time are physically fixed by external clocks, independent boosts may not be admissible. For example, with two exits having $\sigma_e=1$ and fixed clocks on both daughter pages, shifting the origin of time on the parent page leaves the difference $\delta_{e_1}-\delta_{e_2}$ unchanged.

For any bounded measurable observable $f$ on the chain we have
\[
 P_t(f\circ\Pi)(a)=f(\Phi^t_{\rm lin}(\Pi a)).
\]
Hence observations of $r(\lambda)$ alone or of the intervals between transitions cannot recover the choice probabilities. Observables that distinguish the pages are required. Even after normalizing the shifts, the probability of choosing a labeled branch may depend on the state. For example, for two exits and $L_*>0$ one may set
\[
 p_{v1}=\frac{L^2}{L^2+L_*^2},\qquad p_{v2}=\frac{L_*^2}{L^2+L_*^2}.
\]
Here the indices $1,2$ label the exits from $v$. For radial motion only the second exit is chosen, while for $L=L_*$ the two are equiprobable. This is an example of an additional postulate of the model.

\section{A radial particle on an infinite tree}
Consider a massive particle with $L=0$ emerging from the past singularity, and put $0<|E|<1$. Then
\[
 \dot r^2=\frac{2M}{r}-(1-E^2),\qquad r_{\max}=\frac{2M}{1-E^2}>2M.
\]
Having crossed the white hole horizon, the particle reaches a turning point in the exterior region. Since $\ddot r=-M/r^2$, it then falls through the black hole horizon toward $r=0$. On the next page the motion is repeated with the same $|E|$. Substituting $r=r_{\max}\sin^2\theta$ gives the proper time between neighboring seams
\begin{equation}\label{eq:period}
 \Delta\lambda=2\int_0^{r_{\max}}\frac{\dd r}{\sqrt{2M/r-(1-E^2)}}
 =\frac{4r_{\max}}{\sqrt{1-E^2}}\int_0^{\pi/2}\sin^2\theta\,\dd\theta
 =\frac{2\pi M}{(1-E^2)^{3/2}}.
\end{equation}
For $|E|=1$, the outgoing radial massive particle escapes to infinity. For an outgoing radial null particle $\dot r=|E|>0$, and there is likewise no repeated choice.

\subsection{A measure on infinite paths}
Suppose that each seam has $d$ numbered exits with constant probabilities $p_1,\ldots,p_d$. Begin counting on the already selected page immediately after emerging from the past singularity. In the bound case~\eqref{eq:period}, the next choice takes place after $\Delta\lambda$. After $N$ new choices, each page corresponds to a unique word $i_1\ldots i_N$. The probability of this page is $\prod_{j=1}^N p_{i_j}$. For $p_i=1/d$, there are $d^N$ equiprobable pages. If $\max_i p_i<1$, the probability of any individual infinite path is zero, since it is bounded above by $(\max_i p_i)^N$ for every $N$. A nonatomic probability measure on the set of ends of the future tree thus arises.

Using the natural logarithm and the convention $0\log0=0$, the entropy of the distribution of page labels is
\[
 H_N=-\sum_{i_1,\ldots,i_N}\left(\prod_jp_{i_j}\right)
 \log\left(\prod_jp_{i_j}\right)=N H(p),\qquad H(p)=-\sum_i p_i\log p_i.
\]
Indeed, the logarithm of the product gives a sum of $N$ contributions, each of which equals $H(p)$ after summation over the other indices. Hence
\begin{equation}\label{eq:rate}
 \lim_{N\to\infty}\frac{H_N}{N\Delta\lambda}
 =\frac{(1-E^2)^{3/2}}{2\pi M}\,H(p).
\end{equation}
This quantity measures the uncertainty of the Universe label per unit proper time. It does not have the meaning of thermodynamic entropy of the horizon.

\paragraph{Binary tree.}
For $E^2=1/2$, a choice takes place every $4\sqrt2\,\pi M$ of proper time. For $p_1=p_2=1/2$, after two choices the four pages have probabilities $1/4$. For $p_1=1/3$, $p_2=2/3$, we obtain
\[
\begin{array}{c|cccc}
\text{page}&11&12&21&22\\ \hline
\text{probability}&1/9&2/9&2/9&4/9
\end{array}
\]
Pages $12$ and $21$ are distinct although their probabilities are equal. The proper time up to the second choice in both models is $8\sqrt2\,\pi M$.

% Fragment for insertion after the section "A radial particle on an infinite tree"
% and before the conclusion of Entropy.tex.
% The existing notation, environments, labels, and packages of the paper are used.
% Additional bibitems are included in the complete version Entropy-v2.tex.
\section{Entropy of singularities}\label{sec:singularity_entropy}

\subsection{Local entropy of a branching singularity}

Recall that a vertex $v\in V$ corresponds to a Kruskal spacetime, and $S_v$ denotes the common image of its future singular boundary and the past boundaries of all pages $w\in C(v)$. The number of exits from $S_v$ is $d_v=|C(v)|$. For an incoming phase-space state
$z=(\psi,\omega,p_\psi,p_A)\in B_v$
the exit probabilities $p_{vw}(z)$ are specified by the law~\eqref{eq:prob}. In every individual experiment exactly one continuation is realized.

\begin{definition}[Branching entropy of a singularity]
We define the entropy of singularity $S_v$ at a fixed incoming state $z$ by the quantity
\begin{equation}\label{eq:sing_entropy_local}
\displaystyle
 S_{\mathrm{sing}}(v,z)=k_B h_v(z),\qquad
 h_v(z)=-\sum_{w\in C(v)}p_{vw}(z)\ln p_{vw}(z).
\end{equation}
Here $h_v$ is the dimensionless Shannon entropy, and the logarithm is natural,
$0\ln0=0$.
\end{definition}

Definition~\eqref{eq:sing_entropy_local} takes into account the labels of the outgoing pages. If these labels are forgotten, all outgoing data at the common point of the seam coincide in the quotient space, as explained after~\eqref{eq:kernel}. It is precisely the distinguishability of the continuations that creates nonzero entropy.

From the nonnegativity of the relative entropy of the distribution $p_{vw}(z)$ with respect to the uniform distribution we obtain the bounds
\begin{equation}\label{eq:sing_entropy_bound}
 0\le h_v(z)\le\ln d_v.
\end{equation}
The lower bound is attained if and only if the choice is deterministic; the upper bound is attained for $p_{vw}(z)=1/d_v$ for all exits. In particular, the linear book has zero branching entropy, although the curvature at $r=0$ diverges just as it does for a book with several exits. Geometrically identical seams may have different entropies if their probabilistic laws differ.

The quantity~\eqref{eq:sing_entropy_local} is independent of relabeling the exits and of admissible changes of Kruskal coordinates on individual sheets: under the change $z'=F_vz$, the law is transported according to the rule $p'_{vw}(F_vz)=p_{vw}(z)$, and therefore $h'_v(F_vz)=h_v(z)$. This agrees with Theorem~\ref{th:equiv}. For transitive exit symmetry and an invariant choice law we obtain $S_{\mathrm{sing}}(v,z)=k_B\ln d_v$.

\subsection{Entropy of the distribution on a fixed tree}

Fix the initial page $o$ and the incoming state $z_0$ on $S_o$. Consider the future rooted subtree and denote by $V_N$ the set of its vertices at distance $N$ from $o$. For now assume that all admissible realizations make at least the number of transitions under consideration. In particular, this holds for the bound radial trajectories of the preceding section. Since each vertex has finitely many successors, $V_N$ is finite for every finite $N$.

On a tree, a unique path leads from $o$ to each $v\in V_N$, so for fixed initial data the limiting phase-space state $z_v$ before the next transition is uniquely computed along this path, if the next seam is reached. Set $P_0(o)=1$; according to~\eqref{eq:cylinder}, the probability measure on the $N$th generation is defined recursively:
\begin{equation}\label{eq:sing_entropy_tree_prob}
 P_{N+1}(w)=P_N(v)p_{vw}(z_v),\qquad
 v\in V_N,\quad w\in C(v).
\end{equation}
Equivalently, for the path $o=v_0\to v_1\to\cdots\to v_N$,
\[
 P_N(v_N)=\prod_{j=0}^{N-1}p_{v_jv_{j+1}}(z_{v_j}),
 \qquad \sum_{v\in V_N}P_N(v)=1.
\]
States on zero-probability paths need not be defined in subsequent sums. The entropy of the ensemble of possible continuations after $N$ transitions is
\begin{equation}\label{eq:sing_entropy_generation}
 H_N=-\sum_{v\in V_N}P_N(v)\ln P_N(v),\qquad
 S_N=k_B H_N,\qquad H_0=0.
\end{equation}
Since the tree has no merging branches, the entropy of the distribution over pages of a given generation coincides with the entropy of the distribution of all finite histories of length $N$.

\begin{theorem}[On entropy accumulation on a tree]\label{th:sing_entropy}
Under the stated conditions, for arbitrary probabilities~\eqref{eq:prob} we have
\begin{equation}\label{eq:sing_entropy_increment}
S_{N+1}-S_N=\sum_{v\in V_N}P_N(v)S_{\mathrm{sing}}(v,z_v)\ge0.
\end{equation}
Consequently,
\begin{equation}\label{eq:sing_entropy_sum}
 S_N=\sum_{j=0}^{N-1}\sum_{v\in V_j}P_j(v)
 S_{\mathrm{sing}}(v,z_v).
\end{equation}
In particular,
\begin{equation}\label{eq:sing_entropy_tree_bound}
 0\le H_N\le \ln |V_N|,\qquad
 H_{N+1}-H_N\le\sum_{v\in V_N}P_N(v)\ln d_v.
\end{equation}
\end{theorem}
\begin{proof}
We use the absence of merging branches, the recursion~\eqref{eq:sing_entropy_tree_prob}, and normalization of the probabilities:
\begin{align*}
 H_{N+1}
 &=-\sum_{v\in V_N}\sum_{w\in C(v)}
 P_N(v)p_{vw}(z_v)\ln\bigl(P_N(v)p_{vw}(z_v)\bigr)\\
 &=-\sum_{v\in V_N}P_N(v)\ln P_N(v)
   -\sum_{v\in V_N}P_N(v)
      \sum_{w\in C(v)}p_{vw}(z_v)\ln p_{vw}(z_v)\\
 &=H_N+\sum_{v\in V_N}P_N(v)h_v(z_v).
\end{align*}
Summing over generations and using the estimates~\eqref{eq:sing_entropy_bound} completes the proof. The first bound in~\eqref{eq:sing_entropy_tree_bound} is the usual upper bound on the entropy of a finite distribution.
\end{proof}

Equality $S_{N+1}=S_N$ holds if and only if the transition is deterministic at each seam of generation $N$ reached with positive probability. If motion may cease crossing seams, the theorem can be applied to the tree of histories by adding to each terminated history a unique formal continuation, "no further transition," with probability one. This does not imply continuation of the physical geodesic itself onto new pages: it merely retains information about the terminated history. Without this qualification, the conditional entropy of particles that have reached the $N$th generation need not be monotone.

\subsection{Elementary examples of distributions}

\paragraph{1. Linear chain.}
If $d_v=1$ for all $v$, then $P_N(v_N)=1$ for the only vertex of the generation, whence
\[
 S_{\mathrm{sing}}=0,\qquad S_N=0.
\]
The same result is obtained on a branching tree if at every seam reached one of the probabilities equals one.

\paragraph{2. Homogeneous tree with equiprobable exits.}
Suppose each vertex has $d\ge2$ successors and $p_{vw}=1/d$. After $N$ transitions there are $d^N$ equiprobable pages:
\begin{equation}\label{eq:sing_entropy_uniform}
 P_N(v)=d^{-N},\qquad S_N=k_B N\ln d,\qquad
 S_{\mathrm{sing}}=k_B\ln d.
\end{equation}
In particular, for a binary tree the generations $N=1,2,3$ contain respectively $2,4,8$ pages with probabilities $1/2,1/4,1/8$; the entropies are respectively $k_B\ln 2$, $2k_B\ln 2$, and $3k_B\ln 2$. For a ternary tree these quantities equal $k_B\ln3$, $2k_B\ln3$,
$3k_B\ln3$.

\paragraph{3. Binary tree with unequal probabilities.}
Suppose that at each seam the probability of the first exit is $p$, and of the second, $1-p$. For a word of length $N$ containing $m$ first exits and $N-m$ second exits,
\[
 P_N(i_1\ldots i_N)=p^m(1-p)^{N-m},
 \qquad
 S_N=-k_B N\bigl[p\ln p+(1-p)\ln(1-p)\bigr].
\]
For $p=1/3$, we obtain the following distributions and entropies:
\[
\begin{array}{c|c|c}
 N & \text{page probabilities} & S_N/k_B\\ \hline
 0 & 1 & 0\\
 1 & 1/3,\ 2/3 & \ln3-\frac23\ln2\simeq0.6365\\
 2 & 1/9,\ 2/9,\ 2/9,\ 4/9 & 2\ln3-\frac43\ln2\simeq1.2730
\end{array}
\]
Pages with different orderings of the same set of exits remain distinct. Comparing the uniform and nonuniform binary laws shows that the number of possible pages is the same, but their entropies differ.

\begin{figure}[htbp]
\centering
\includegraphics[width=0.85\textwidth]
{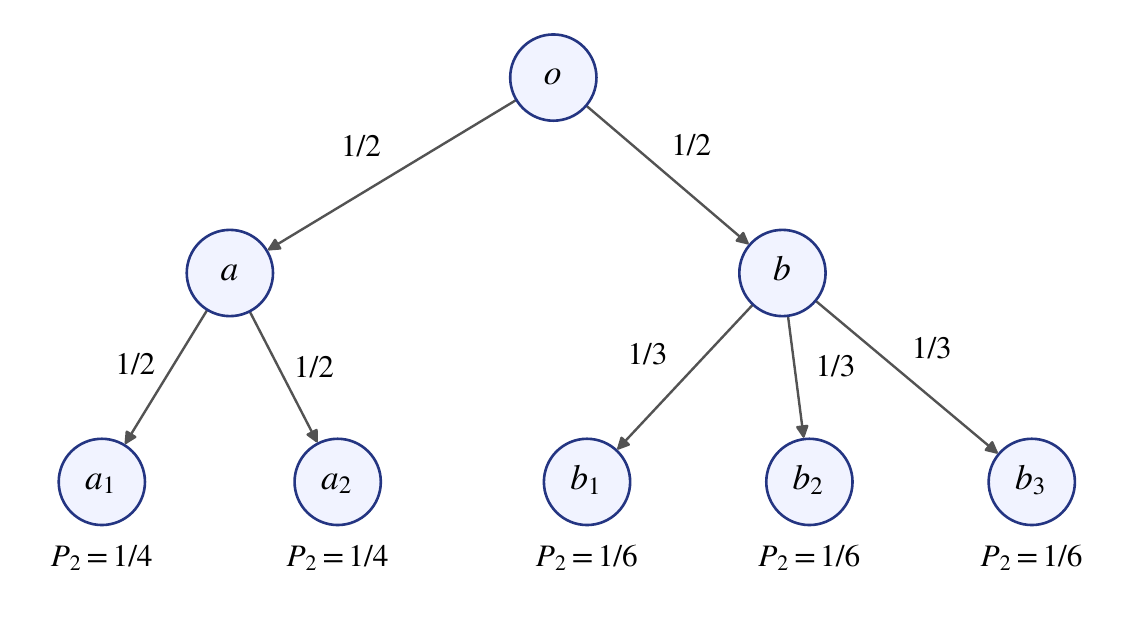}
\caption{Probabilities of the edges and second-generation pages on a tree with an inhomogeneous number of exits. Each page in the next generation can be continued further.}
\label{fig:sing_entropy_irregular}
\end{figure}

\paragraph{4. Inhomogeneous tree.}
Let there be two equiprobable exits from $o$ to $a$ and $b$, with two pages accessible from $a$ and three from $b$. At each of these seams the choice is equiprobable. The distribution of the second generation is shown in Fig.~\ref{fig:sing_entropy_irregular}.
We have
\[
 P_2=\left(\frac14,\frac14,\frac16,\frac16,\frac16\right),
 \qquad
 \frac{S_2}{k_B}=\ln2+\frac12\ln2+\frac12\ln3
 =\ln(2\sqrt6)\simeq1.5890.
\]
In particular, local equiprobability of exits does not imply equiprobability of pages in a given generation. If only the probabilities of transitions from $o$ are changed to $2/5$ and $3/5$, all five second-generation pages will have probability $1/5$ and $S_2=k_B\ln5$, i.e., the entropy of the second generation attains its maximum.

\subsection{An ensemble of probabilistic trees}\label{subsec:tree_ensemble}

So far the tree $\mathcal T$ and the transition law have been fixed. More generally, one may consider an ensemble of probabilistic trees: each realization of the geometry and transition law corresponds to a pair $\mathfrak t_a=(\mathcal T_a,p^{(a)})$. Let $q_a\ge0$, $\sum_a q_a=1$, be the probabilities of these pairs in a finite or countable ensemble. Denote the conditional distribution over the $N$th generation of tree $\mathfrak t_a$ by $P_N^{(a)}(v)$. For simplicity we take the initial data on each tree as fixed and assume the existence of the transitions under consideration. Denote by $X_N$ the random vertex of the $N$th generation. The joint distribution over the ensemble of trees and pages is
\begin{equation}\label{eq:sing_entropy_ensemble_prob}
 \mathbb P(A=a,X_N=v)=q_a P_N^{(a)}(v).
\end{equation}
Pages on different trees are distinguished by the label $a$. By the chain rule for Shannon entropy,
\begin{equation}\label{eq:sing_entropy_ensemble}
S_N^{\mathrm{ens}}=
 k_B H(q)+\sum_a q_a S_N^{(a)},\qquad
 H(q)=-\sum_a q_a\ln q_a.
\end{equation}
Here the entropies under consideration are assumed finite, or the equality is understood in the extended nonnegative sense. The first term characterizes uncertainty in the choice of the tree itself, and the second is the mean entropy of continuations on the selected tree. The conditional entropy given the tree is $\sum_a q_a S_N^{(a)}$, without the first term. If the tree is physically fixed, $H(q)=0$, and we return to~\eqref{eq:sing_entropy_generation}. Thus the ensemble of trees is an additional probabilistic structure; it is not required to define local singularity entropy.

\paragraph{Example.}
Suppose a homogeneous binary tree with equiprobable exits is selected with probability $q$, and the analogous ternary tree with probability $1-q$. Then
\[
 \frac{S_N^{\mathrm{ens}}}{k_B}
 =-q\ln q-(1-q)\ln(1-q)+N\bigl[q\ln2+(1-q)\ln3\bigr].
\]
For an equiprobable choice of trees ($q=1/2$),
\begin{equation}\label{eq:sing_entropy_ensemble_example}
 S_N^{\mathrm{ens}}=k_B\left(\ln2+\frac N2\ln6\right).
\end{equation}
In particular, at $N=0$ the initial entropy equals $k_B\ln2$; its origin is ignorance of the tree type rather than a transition through the singularity that has already occurred. The mean entropy increment per transition is
$k_B\ln\sqrt6$.

\subsection{Entropy of a particle ensemble and its growth rate}

The relation between information entropy and Hamiltonian dynamics can also be traced for an ensemble of incoming particles. Let a normalized density $f_v$ on $B_v$ be given with respect to the canonical measure $\dd\mu$ introduced in considering the distribution of the flux at the seam. At the exits from $S_v$ we have
$f_w^{\rm out}=(p_{vw}f_v)\circ R_{(v,w)}^{-1}$.
Define the entropies of the density description at the entrance and on the disjoint union of the labeled outgoing sections by the respective formulas
\[
 S^{\rm in}_{\mathrm G}=-k_B\int_{B_v}f_v\ln f_v\,\dd\mu,
 \qquad
 S^{\rm out}_{\mathrm G}=-k_B\sum_{w\in C(v)}
 \int f_w^{\rm out}\ln f_w^{\rm out}\,\dd\mu.
\]
The logarithms of the densities are understood relative to a consistently normalized reference measure on the incoming and outgoing sections; assume the integrals are finite. Since each map $R_{(v,w)}$ is symplectic, the measure is preserved under the change of variables. Therefore
\begin{align*}
 S^{\rm out}_{\mathrm G}
 &=-k_B\int_{B_v}\sum_{w\in C(v)}
 p_{vw}(z)f_v(z)\ln\bigl(p_{vw}(z)f_v(z)\bigr)\,\dd\mu(z)\\
 &=S^{\rm in}_{\mathrm G}
 +\int_{B_v}f_v(z)S_{\mathrm{sing}}(v,z)\,\dd\mu(z).
\end{align*}
Thus we obtain the equality
\begin{equation}\label{eq:sing_entropy_gibbs}
 S^{\rm out}_{\mathrm G}-S^{\rm in}_{\mathrm G}
 =\int_{B_v}f_v(z)S_{\mathrm{sing}}(v,z)\,\dd\mu(z)\ge0.
\end{equation}
Entropy growth in this model is compatible with preservation of the canonical measure on each individually chosen transition. A nonnegative contribution arises from the distribution of probability among distinguishable sheets. It vanishes for deterministic continuation.

For a bound radial massive particle with $0<|E|<1$ and identical masses $M$ on all sheets, the branching times are independent of the realization. If proper time $t$ is measured from emergence from the past singularity of the selected page, the number of completed transitions immediately after the next choice is $N(t)=\lfloor t/\Delta\lambda\rfloor$ (at the seams themselves we use the right-hand limit of the page label). Here from~\eqref{eq:period}
\[
 \Delta\lambda=\frac{2\pi M}{(1-E^2)^{3/2}}.
\]
On a homogeneous tree with constant probability vector $p$, from~\eqref{eq:rate} we obtain the mean entropy growth rate
\begin{equation}\label{eq:sing_entropy_rate}
\lim_{t\to\infty}\frac{S_{N(t)}}{t}
 =\frac{k_B(1-E^2)^{3/2}}{2\pi M}
    \left(-\sum_{i=1}^{d}p_i\ln p_i\right).
\end{equation}
In particular, for equiprobable exits this rate is proportional to $\ln d$. The formula describes the mean accumulation rate: at finite times the entropy changes discontinuously at the instants of transition, rather than continuously.

\subsection{Distinction from horizon entropy}

For a Schwarzschild black hole the Bekenstein--Hawking entropy in units $G=c=1$ is
$S_{\mathrm{BH}}=k_B A_H/(4\hbar)=4\pi k_B M^2/\hbar$.
It is determined by the mass $M$. In the constructed model, by contrast, $S_{\mathrm{sing}}(v,z)$, $S_N$, and $S_N^{\mathrm{ens}}$ depend on the tree structure and the probabilistic transition law. For unchanged $M$, one can have either a linear book with zero branching entropy or a $d$-ary tree with local entropy $k_B\ln d$. Under the conditions of Theorem~\ref{th:equiv}, the radial dynamics of an individual particle and the intervals between transitions do not change.

Consequently, in the class of models under consideration, knowledge of the mass alone is insufficient to specify the stochastic dynamics beyond the singularity: data about the tree $\mathcal T$ and the law $p$ are needed. If the tree structure itself is random, the law $q$ is also needed. In this sense, alongside horizon entropy there arises an independent information characteristic of the central singularity. Equations~\eqref{eq:sing_entropy_increment} and~\eqref{eq:sing_entropy_gibbs} establish nondecrease of the corresponding information entropy for the specified stochastic continuation. They do not imply that the entropy obtained is the thermodynamic entropy of the black hole. In particular, additivity of $S_{\mathrm{BH}}+S_{\mathrm{sing}}$ as a thermodynamic quantity, the origin of the probabilities $p_{vw}$, and the physical interpretation of the choice of tree require independent justification.

\section{Generalization to the Reissner--Nordstr\"om metric}
\label{sec:RN_extension}

Consider a subextremal charged black hole ($0<|Q|<M$, $G=c=1$) and its exact maximally analytically extended spacetime~\cite{HawkingEllis,MTW}. The metric takes the form
\begin{equation}\label{eq:RN_metric}
 ds^2=-f(r)\dd t^2+\frac{\dd r^2}{f(r)}
       +r^2\dd\Omega_2^2,\qquad
 f(r)=1-\frac{2M}{r}+\frac{Q^2}{r^2},
 \quad r_\pm=M\pm\sqrt{M^2-Q^2}.
\end{equation}
The horizons $r=r_\pm$ are regular in the exact solution. Unlike the Schwarzschild case, the singularity $r=0$ is timelike: for $0<r<r_-$, we have $f(r)>0$. Hence the notions of future and past spacelike singular boundaries must be replaced by the notions of incoming and outgoing boundary phase-space data.

For a neutral causal geodesic with energy $E$, squared angular momentum $L^2$, and normalization
$g(\dot x,\dot x)=-\kappa$, $\kappa\in\{0,1\}$,
\begin{equation}\label{eq:RN_radial}
 \dot r^{\,2}=E^2-f(r)\left(\kappa+\frac{L^2}{r^2}\right),
 \qquad \dot t=\frac{E}{f(r)}.
\end{equation}
A dot denotes differentiation with respect to the affine parameter $\lambda$. Since $f(r)\sim Q^2/r^2$ as $r\to0$, massive geodesics and null geodesics with $L\ne0$ do not reach the central singularity. Only radial null geodesics ($\kappa=L=0$, $E\ne0$) can reach it. For these, $\dot r=\pm |E|$; the geodesic terminates in finite affine time. Orient the interior static coordinate $t$ on the two selected pages so that $E>0$ corresponds to the future direction.

To construct motion across the seam, introduce in the region $0<r<r_-$ a local radial coordinate
\begin{equation}\label{eq:RN_tortoise}
 u(r)=\int_0^r\frac{\dd s}{f(s)}
       =\frac{r^3}{3Q^2}+O(r^4).
\end{equation}
Along a chosen route set $x=-u(r)$ on the incoming sheet and $x=u(r)$ on the outgoing sheet. In the radial sector at fixed angular point $\omega$, the metric on each sheet is
$f(r)(-\dd t^2+\dd x^2)$.
The gluing prescription consists in preserving $(t,\omega,p_t)$ (and hence $E=-p_t$) and choosing the outgoing radial branch. The regularized null constraint is
\begin{equation}\label{eq:RN_hamiltonian}
 K=fH=\frac12\left(-p_t^2+p_x^2\right)=0,
 \qquad p_t=-E,\quad p_x=E>0.
\end{equation}
It is smooth at $x=0$; in the parameter $s$ of this Hamiltonian
$\dd x/\dd s=\dd t/\dd s=E$.
On the open sheets, $\dd\lambda/\dd s=f(r)$. Despite the divergence $f(r(x))=O(|x|^{-2/3})$, this reparametrization is locally integrable. In particular, $r=E|\lambda-\lambda_0|$ at the seam crossing. Thus, once the outgoing page is selected, a unique local continuation of a radial null geodesic has been constructed. On the radial reduced section at fixed $\omega$, the law preserves the one-form $p_t\dd t$ and the symplectic structure.

By gluing several copies of the corresponding regions (or of entire maximally extended Reissner--Nordstr\"om spacetimes) to each accessible singular boundary, we obtain a book with a tree of allowed continuations. Here the tree is an additional gluing structure, not the standard diagram of analytic extension. Let $z=(t,\omega,p_t)$ and let $p_{vw}(z)$ be the exit probabilities. For a singularity that has been reached, definition~\eqref{eq:sing_entropy_local} applies exactly:
\begin{equation}\label{eq:RN_entropy}
 S_{\mathrm{sing}}^{\mathrm{RN}}(v,z)
 =-k_B\sum_{w\in C(v)}p_{vw}(z)\ln p_{vw}(z).
\end{equation}
Formulas~\eqref{eq:sing_entropy_increment} and~\eqref{eq:sing_entropy_ensemble} do not depend on the form of the metric. For a single singularity transition with $d$ equiprobable exits, the entropy is $k_B\ln d$. However, on identical sheets, an outgoing radial null geodesic has $r$ strictly increasing up to infinity in the maximal extension, so it has no repeated collision with $r=0$. Hence the constant entropy growth rate formula~\eqref{eq:sing_entropy_rate} is inapplicable here. Branching entropy is not determined by the entropy of the outer horizon
$S_{\mathrm{BH}}^{\mathrm{RN}}=\pi k_B r_+^2/\hbar$.

\section{Generalization to the Kerr metric}
\label{sec:Kerr_extension}

Let $0<|a|<M$, where $a=J/M$ is the specific angular momentum. In Boyer--Lindquist coordinates, the Kerr metric can be written in the form~\cite{HawkingEllis,Carter1968Kerr}
\begin{align}
 ds^2={}&-\frac{\Delta}{\Sigma}
       (\dd t-a\sin^2\theta\,\dd\phi)^2
 +\frac{\Sigma}{\Delta}\dd r^2+\Sigma\dd\theta^2
 \nonumber\\
 &+\frac{\sin^2\theta}{\Sigma}
       ((r^2+a^2)\dd\phi-a\dd t)^2,\label{eq:Kerr_metric}\\[-2pt]
 \Sigma={}&r^2+a^2\cos^2\theta,\qquad
 \Delta=r^2-2Mr+a^2,\qquad
 r_\pm=M\pm\sqrt{M^2-a^2}.\nonumber
\end{align}
The horizons $\Delta=0$ are not singularities of the exact solution. The curvature singularity is the ring $\Sigma=0$, i.e., $r=0$, $\theta=\pi/2$. Away from the ring, the transition across $r=0$ may be an ordinary analytic continuation into the region of negative $r$; it does not require a stochastic choice.

Denote $E=-p_t$, $L_z=p_\phi$, and by $\mathcal C$ the Carter constant in the normalization in which it vanishes for equatorial motion. The separated geodesic equations take the form
\begin{align}
 \Sigma^2\dot r^{\,2}&=\mathcal R(r),
 &\mathcal R(r)&=P(r)^2-\Delta\bigl[\kappa r^2+
                  (L_z-aE)^2+\mathcal C\bigr],\label{eq:Kerr_R}\\
 \Sigma^2\dot\theta^{\,2}&=\Theta(\theta),
 &\Theta(\theta)&=\mathcal C-\cos^2\theta
                  \left[a^2(\kappa-E^2)
                     +\frac{L_z^2}{\sin^2\theta}\right],
 \label{eq:Kerr_Theta}
\end{align}
where $P(r)=E(r^2+a^2)-aL_z$. At the ring, $\mathcal R(0)=-a^2\mathcal C$, $\Theta(\pi/2)=\mathcal C$. Nonnegativity of both potentials requires $\mathcal C=0$. A stronger result is that causal geodesics reaching the ring lie entirely in the equatorial plane \cite{Carter1968Kerr}. We therefore consider precisely the equatorial sector $\theta=\pi/2$, $p_\theta=0$ and approach to the ring from the side
$r>0$.

Set $b=L_z-aE$. For $b\ne0$ we have $\mathcal R(r)=2Mb^2r+O(r^2)$; in particular, the ring is reached in finite affine time. On the incoming sheet introduce $x=-\sqrt r$, on the outgoing sheet $x=\sqrt r$. Inside the collar $\Delta>0$ put $P_x=2xp_r$. From the mass-shell constraint $p_r=\pm\sqrt{\mathcal R(r)}/\Delta$ it follows that for motion with increasing $x$
\begin{equation}\label{eq:Kerr_match}
 P_x=\frac{2|x|\sqrt{\mathcal R(x^2)}}{\Delta(x^2)},
 \qquad
 \mathcal H_x=-P_x
 =-\frac{2x^2\sqrt{2Mb^2+O(x^2)}}{\Delta(x^2)}.
\end{equation}
The last expression is smooth in $x$ and the tangential momenta in a neighborhood of each state with $b\ne0$: the expression under the square root is a smooth positive function. The reduced Hamiltonian system parametrized by $x$ has coordinates $(t,\phi,p_t,p_\phi)$. Upon identification of these data on neighboring pages it continues uniquely through $x=0$: $E,L_z$, and $\mathcal C=0$ are preserved. The gluing law preserves the canonical one-form $p_t\dd t+p_\phi\dd\phi$ on the equatorial sections and is therefore symplectic. A future-directed outgoing branch on a consistently oriented page is chosen.

The affine parameter is recovered by the formula
\begin{equation}\label{eq:Kerr_affine}
 \frac{\dd\lambda}{\dd x}
 =\frac{2|x|^5}{\sqrt{\mathcal R(x^2)}}
 =\frac{2x^4}{\sqrt{2M}\,|b|}(1+O(x^2)).
\end{equation}
This function is integrable and positive for $x\ne0$; in particular, $r\asymp|\lambda-\lambda_0|^{2/5}$. The exceptional case $b=0$ with $\kappa=1$ does not lead to approach to the ring. For $b=0$, $\kappa=0$, $E\ne0$, we have $\mathcal R=E^2r^4$, $\dot r=\pm|E|$, and
$\dot t=E(r^2+a^2)/\Delta$, $\dot\phi=aE/\Delta$.
We also obtain from this finite tangential data and an explicit radial continuation onto the chosen sheet with $r>0$. Continuation to the ring from the side $r<0$ is not considered in this section.

For identical sheets and conserved integrals of motion, transitions in the sector under consideration cannot accumulate in finite affine time: if a repeated collision occurs, the particle must first leave some collar $0<r<\epsilon$, where $\mathcal R>0$. The time taken to reach $r=\epsilon$ and return is no less than
$2\int_0^\epsilon r^2\dd r/\sqrt{\mathcal R(r)}>0$.
This local construction does not assert existence of a single complete flow for all states on an arbitrary gluing of maximal Kerr spacetimes.

Now associate with each reachable ring seam a set of exits into several identical Kerr spacetimes with probabilities $p_{vw}(z)$, $z=(t,\phi,p_t,p_\phi)$ in the equatorial sector. We obtain a tree of possible continuations and the information entropy
\begin{equation}\label{eq:Kerr_entropy}
 S_{\mathrm{sing}}^{\mathrm{Kerr}}(v,z)
 =-k_B\sum_{w\in C(v)}p_{vw}(z)\ln p_{vw}(z).
\end{equation}
In particular, for $d$ equiprobable exits, $S_{\rm sing}=k_B\ln d$. On the tree of histories the same entropy accumulation formulas apply as in Section~\ref{sec:singularity_entropy}; for trajectories that do not reach the ring, there is no contribution from branching at the singularity. If on identical pages a trajectory actually returns to the ring through one and the same simple radial turning point $r_*>0$, then the interval between branching events equals
\begin{equation}\label{eq:Kerr_entropy_rate}
 \Delta\lambda=2\int_0^{r_*}\frac{r^2\dd r}{\sqrt{\mathcal R(r)}},
 \qquad
 \lim_{\lambda\to\infty}\frac{S_{N(\lambda)}}{\lambda}
 =\frac{k_B}{\Delta\lambda}
       \left(-\sum_i p_i\ln p_i\right),
\end{equation}
for constant probabilities $p_i$. For a massive particle, $\lambda$ is proper time. The condition that repeated returns exist is essential and is not assumed for arbitrary geodesics.

Consequently, also for a rotating black hole within such a model, the parameters $M,J$ are insufficient to determine probabilistic continuation at the ring. The entropy of the outer horizon
$S_{\mathrm{BH}}^{\mathrm{Kerr}}=\pi k_B(r_+^2+a^2)/\hbar$
determines neither the transition law nor the distribution over the ensemble of trees. Both generalizations considered assume exact stationary solutions; the stability of the inner horizon with respect to perturbations (in particular, the mass inflation effect near the Cauchy horizon~\cite{PoissonIsrael1990}) and the global causal properties of multisheet spacetimes require independent analysis.

\section{Conclusion}

In the present work, an approach is proposed to the problem of continuing the motion of a free particle beyond a black hole singularity. Rather than eliminating the curvature singularity or modifying the metric in its neighborhood, we enlarge the class of geometric spaces under consideration and prescribe a law for continuation of dynamics at the singular boundary. The future singular boundary of one Kruskal spacetime is identified with the past singular boundary of one or more other Kruskal spacetimes. The resulting construction is an analogue of a billiard book whose graph of allowed transitions has the structure of a directed tree. On each open sheet the original Schwarzschild--Kruskal metric is retained, whereas a regular Lorentzian metric is not defined at the seam itself. Therefore the proposed continuation does not contradict results on geodesic incompleteness and inextendibility of spacetime in the category of Lorentzian manifolds.

An essential result of the work is the construction of Hamiltonian dynamics on such a multisheet space. Despite the divergence of certain momentum components as the singularity is approached, finite tangential phase-space data exist, enabling the formulation of a symplectic transition law from one sheet to another. The use of Hamiltonian regularization and, in the radial sector, a separate reduction of the mass-shell constraint makes it possible to prove existence and uniqueness of a complete continuous flow along a fixed route (Theorem~\ref{th:flow}). On open sheets its trajectories are causal geodesics; at transitions the mass-shell constraint, angular momentum, and the absolute value of energy are preserved. Successive transitions do not accumulate in finite affine time.

Determinism of motion along a chosen route is compatible with nonuniqueness in the choice of the route itself. At each singular seam a probability distribution over the possible exits is specified. For a fixed probabilistic law, one obtains piecewise-deterministic Markov dynamics uniquely determined in distribution (Theorem~\ref{th:law}). It is the set of possible histories of motion that branches, not the particle itself: each realization corresponds to a single trajectory. For identical sheets and the isometric gluings under consideration, under admissible coordinate matching all realizations project onto the same deterministic trajectory of the linear book (Theorem~\ref{th:equiv}). In particular, measurements of the radial coordinate and the intervals between successive transitions do not by themselves determine the choice of branch.

On this basis, we introduce the information entropy of a branching singularity
\[
 S_{\mathrm{sing}}(v,z)=-k_B
 \sum_{w\in C(v)}p_{vw}(z)\ln p_{vw}(z),
\]
characterizing uncertainty in the continuation of a geodesic for a given incoming state. In the presence of $d_v$ equiprobable exits it equals $k_B\ln d_v$, while for deterministic continuation it vanishes. For the distribution over generations of a tree without merging branches, the entropy accumulation law is established:
\[
 S_{N+1}-S_N=
 \sum_{v\in V_N}P_N(v)S_{\mathrm{sing}}(v,z_v)\geq0
\]
under the conditions of Theorem~\ref{th:sing_entropy}. For an ensemble of particles, the entropy increase at a seam is determined by the mean value of the local branching entropy (formula~\eqref{eq:sing_entropy_gibbs}), which is compatible with conservation of the canonical measure on each individually chosen transition.

Also important is the distinction between uncertainty in the choice of route on a fixed tree and uncertainty in the choice of the tree itself together with the transition law. If an ensemble of probabilistic trees with probabilities $q_a$ is specified, the joint entropy takes the form
\[
 S_N^{\mathrm{ens}}=
 -k_B\sum_a q_a\ln q_a+\sum_a q_a S_N^{(a)}.
\]
The first term characterizes uncertainty in the choice of the multiverse, and the second the mean uncertainty in continuing motion in the selected multiverse. Thus, within the proposed model, mass $M$ alone is insufficient to describe the possible continuations of motion beyond the singularity of a spherically symmetric black hole: data about the gluing structure and probabilistic law are also required. For the same mass and hence the same Bekenstein--Hawking horizon entropy, different values of the information entropy of the singularity, including zero, can be obtained.

The proposed construction admits local generalizations to the exact stationary Reissner--Nordstr\"om and Kerr metrics. In the former case, continuation is constructed for radial null geodesics reaching the central singularity, and in the latter for the equatorial geodesics under consideration reaching the ring singularity. The information entropy formulas also apply to these cases after the choice law for the outgoing page is specified; however, the existence of repeated transitions depends on the nature of the motion and is not a general property of all geodesics.

The question of the physical nature of transition probabilities and of the distribution over the ensemble of trees remains open. In particular, it is of interest to investigate whether quantum dynamics can determine these probabilities and thereby give additional physical meaning to singularity entropy. Other directions for further investigation concern stability of the construction under changes in the geometry of the sheets and the inclusion of perturbations of the inner horizons of charged and rotating black holes.

We emphasize that the entropy obtained is an information characteristic of the set of possible continuations, rather than the thermodynamic entropy of the horizon. The question of its relation to black hole thermodynamics, including the possibility of an additive contribution to the Bekenstein--Hawking entropy, requires independent physical justification. At the same time, the constructed model shows how nonuniqueness in the continuation of motion beyond the singularity can be described quantitatively without eliminating the curvature singularity itself. Since in this approach a black hole is characterized not only by its mass but also by a probability distribution, this opens up new possibilities for addressing the information loss problem.

\subsection*{Aknowledgement} The author is grateful to I. Aref'eva, V. Frolov, and V. Sakbaev for useful discussions. 
The author has used AI for some computations and to help with writing the paper, and takes full responsibility for its content, accuracy, and scientific conclusions.

\end{document}